\documentclass[12pt,a4paper]{article}
\usepackage[utf8]{inputenc}
\usepackage[english]{babel}
\usepackage[margin=25mm]{geometry}
\usepackage{amsmath}
\usepackage[varg]{txfonts}
\usepackage{microtype}
\usepackage{color,graphicx,float,booktabs}
\usepackage[font=footnotesize,labelfont=bf,labelsep=period]{caption}
\usepackage[numbers,round,semicolon]{natbib}
\usepackage[hidelinks]{hyperref}
\hypersetup{
  pdftitle={Elasticity, plasticity, and spatial organization of charge order superstructures},
  pdfauthor={Mengyu Gao, Yunong Wang, Zhenzhong Shi}
}
\title{Elasticity, plasticity, and spatial organization of charge order superstructures}
\author{Mengyu Gao$^{1,2}$, Yunong Wang$^{1,2}$, Zhenzhong Shi$^{1,2\ast}$}
\date{November 6, 2026}

\makeatletter
\renewcommand{\maketitle}{%
  \begin{center}
    \parbox{0.9\linewidth}{\centering\LARGE\bfseries \@title}\par
    \vspace{12pt}
    {\large \@author\par}
    \vspace{7pt}
    {\small
    $^{1}$\,Institute for Quantum Science, School of Physical Science and Technology,\\
    Soochow University, Suzhou 215006, China\par
    \smallskip
    $^{2}$\,Jiangsu Key Laboratory of Frontier Material Physics and Devices,\\
    Soochow University, Suzhou 215006, China\par
    \medskip
    E-mail: \href{mailto:zzshi@suda.edu.cn}{zzshi@suda.edu.cn}\par
    \smallskip
    \@date\par}
  \end{center}%
}
\makeatother

\begin{document}
\maketitle

\begin{abstract}
Understanding charge order physics requires considering not only the origin of the charge modulation but also how it deforms, relaxes, and organizes in space. This review examines charge order as an emergent superstructure through its elasticity, plasticity, and spatial organization. We start with the classical framework of phase rigidity and collective pinning, which provides a basis for understanding charge density wave (CDW) deformation and sliding. Extending this framework to layered materials, however, raises new questions, as experiments reveal significant differences from the behavior established in quasi-one-dimensional conductors. Another limitation of the purely elastic picture arises when phase slips and dislocations provide additional pathways for plastic relaxation. These processes are often investigated through electrical transport measurements and complementary techniques sensitive to the spatial and temporal correlations of the CDW. As spatial phase correlations weaken, the organization of charge order into domains and other patterns becomes increasingly important. This spatial organization is often shaped by various constraints. The competition between phase rigidity and lattice commensurability gives rise to solitons, discommensurations, and domain patterns, while interlayer interactions influence the three-dimensional arrangement of charge modulations. We use 1$T$-TaS$_2$ and related layered compounds as examples to illustrate how in-plane organization, CDW stacking, and interlayer charge transfer influence electronic states even when the local modulation remains largely intact. Moreover, charge order may compete with superconductivity or become intertwined with spin and superconducting orders, as illustrated in striped cuprates. By tracing these developments, we aim to connect classical collective CDW physics with modern studies of charge order in quantum materials, providing a unified perspective across materials with different microscopic origins.
\end{abstract}

%
% Uncomment for keywords

\section{Introduction}
\label{sec:introduction}

Charge order physics involves two closely connected questions: (1) what causes a charge modulation to form, and (2) how the resulting modulation is organized and responds once established. The first question addresses the roles of electronic susceptibility~\cite{Johannes2008}, electron--phonon coupling~\cite{Pouget2016,Weber2011}, and electronic correlations~\cite{Frano2020,SilvaNeto2024} in selecting the ordering wave vector and modulation pattern~\cite{Rossnagel2011,Hwang2024,Christensen2021}. The second examines how the modulation deforms~\cite{McMillan1975,Brazovskii2004}, moves collectively~\cite{Gruner1988,Monceau2012,Reichhardt2017}, maintains spatial coherence~\cite{Chatterjee2015}, and organizes its different domains, components, and layers~\cite{McMillan1976,Ritschel2018}. The early Peierls--Fr\"ohlich picture already provides a common starting point for both of these questions. It describes the formation of a periodic modulation through a coupled electronic--lattice instability in one dimension~\cite{Pouget2016}, while introducing a collective pattern capable of deformation and motion~\cite{McMillan1975,Gruner1988}. However, the microscopic origins of charge order extend beyond a simple nesting picture, with electron--phonon coupling and electronic correlations playing significant roles in many materials including quasi-one-dimensional conductors~\cite{Pouget2016}, layered dichalcogenides~\cite{Rossnagel2011,Hwang2024}, kagome metals~\cite{Wilson2024}, and cuprates~\cite{Frano2020,SilvaNeto2024}. The resulting charge modulation, on the other hand, also experiences various constraints that may favor different local phases, periodicities, or spatial arrangements. In this review, we focus on the second question and suggest that the organization and response of charge modulations provide common ground for understanding charge order physics across materials with different microscopic origins. More specifically, we ask three questions: (1) How do phase rigidity and pinning govern collective response and spatial coherence? (2) When does elastic deformation yield to plastic rearrangement, and what governs the subsequent relaxation of the charge modulation? (3) How do the competing constraints from disorder, lattice commensurability, interlayer coupling, and other electronic orders shape the spatial organization and properties of charge order systems? 

%%%%%%%%%%%%%%%% Figure 1 %%%%%%%%%%%%%%%%%%%%
\begin{figure}[H]%
\centerline{\includegraphics[width=1.0\textwidth]{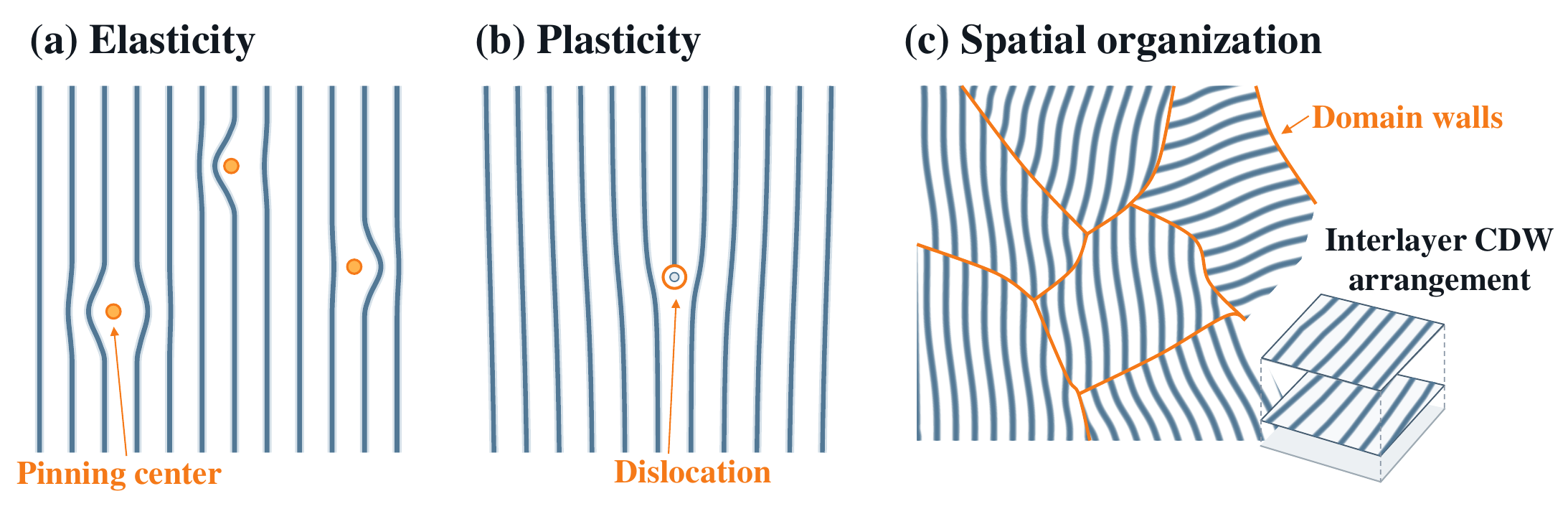}}
\caption{Schematic illustration of the three connected aspects of charge order physics. The blue lines represent CDW wavefronts.
(a) Elasticity: pinning centers produce smooth phase distortions while preserving the continuity of the wavefronts.
(b) Plasticity: dislocations introduce singularities in the phase field, allowing irreversible rearrangement through their creation or motion.
(c) Spatial organization: domains with different phase alignments are separated by domain walls, while the relative arrangement of CDW modulations between neighboring layers introduces additional degrees of freedom.}
\label{fig:fig1}
\end{figure}
%%%%%%%%%%%%%%%%%%%%

Historically, the terms charge order and charge density wave (CDW) have often been used interchangeably, although charge order has a broader meaning. Throughout this review, we use ``charge order'' as a general term for spatial modulations of the electronic charge distribution, including conventional CDWs and charge stripes. We use ``CDW'' when emphasizing the wave-like character of the modulation, particularly its phase elasticity and collective dynamics. 

In a CDW, phase rigidity arises because displacing one region relative to another changes their phase relationship and costs energy~\cite{McMillan1975,Brazovskii2004}. In the presence of disorder, the spatial coherence of a CDW is limited, resulting in a finite phase-correlation length. In quasi-one-dimensional conductors, the competition between elastic rigidity and impurity pinning governs the collective CDW response, as extensively investigated through experiments such as electrical transport and noise measurements~\cite{Monceau1976,Fleming1979}. Extending this picture to layered CDWs raises further questions, as the dimensionality of the modulation, its spatial correlations, and the strength of pinning do not necessarily follow the structural anisotropy of the host. For example, rare-earth tritellurides and $1T$-TiSe$_2$ exhibit collective motion in a layered host, but their threshold behavior challenges a straightforward extension of the conventional weak-pinning picture~\cite{Sinchenko2014,Wei2024}.

Elastic deformation is not the only way to accommodate nonuniform constraints. Unequal pinning, boundaries, and conversion between normal and collective current near contacts may cause pronounced phase strain to accumulate~\cite{Maher1992}. Phase slips and dislocations provide pathways for releasing this strain through localized changes in phase organization~\cite{Coppersmith1990,LeBolloch2005}, as revealed by spatially resolved current-conversion experiments~\cite{Requardt1998} and controlled shear measurements~\cite{ONeill2004,Isakovic2006}. These processes often break the spatial and temporal continuity of the CDW and give rise to CDW domains.

The question of spatial organization follows naturally from these considerations. Moreover, lattice commensurability, when taken into account, might favor localized phase distortion instead of a uniform phase gradient. McMillan's discommensuration description shows how locally commensurate regions separated by phase-changing boundaries accommodate a global mismatch~\cite{McMillan1976}. Such domain networks are part of an equilibrium ordered state in many materials~\cite{Nakanishi1977}. The nearly commensurate phase of $1T$-TaS$_2$ provides a well-established example, with local Star-of-David motifs arranged into domains separated by discommensurate regions~\cite{Wu1989,Spijkerman1997}. 

In layered materials, an additional question is how the in-plane charge patterns are arranged relative to neighboring layers. This organization influences the electronic state even when the local modulation remains largely intact, as illustrated by the stacking-dependent electronic properties of $1T$-TaS$_2$~\cite{Ritschel2018,Lee2019,Tiwari2026}. In compounds containing inequivalent or mismatched layers, interlayer charge transfer and structural constraints further influence the modulation and its electronic properties~\cite{Almoalem2024,Date2026,Sajan2026}. 

Coupling to spin order and superconductivity introduces additional constraints on the spatial organization of charge order. Stripe-ordered cuprates provide an important example, where the relationships between charge, spin, and superconducting orders have motivated pair density wave (PDW) descriptions~\cite{Tranquada1995,Berg2007,Agterberg2020}. The spatial arrangement and defects of these coupled orders may influence superconducting phase coherence~\cite{Agterberg2008,Berg2009,Shi2020,Shi2020a}. Charge order may also compete with superconductivity, as observed in several cuprates and conventional CDW materials~\cite{Chang2012,Shi2020b}. These examples raise the broader question of how spatial organization and competition between different orders influence their stability and collective properties.

Existing reviews provide important foundations for understanding different aspects of charge order physics, from classical collective CDW dynamics~\cite{Gruner1988,Monceau2012} and pinning or plastic flow in driven media~\cite{Brazovskii2004,Reichhardt2017} to charge order in layered materials~\cite{Rossnagel2011,Hwang2024,Wilson2024} and stripe or pair density wave physics~\cite{Frano2020,Fradkin2015,Agterberg2020}. However, given the vast amount of literature accumulated over many decades of research, developing a unified perspective remains challenging, as different aspects of charge order have attracted attention at different times. Here, we aim to connect these developments by viewing charge order as an emergent superstructure and drawing on selected experimental and theoretical studies to establish a coherent physical picture linking elastic deformation, defect-mediated relaxation, and spatial organization.

Section~\ref{sec:elastic} develops the basic elasticity of charge order and examines collective pinning, phase coherence, and the dimensionality of the response. Section~\ref{sec:plastic} considers phase slips and dislocations, creep and memory in pinned states, and plastic reorganization in sliding states. Section~\ref{sec:textures} introduces the additional concepts of spatial organization and then examines in-plane domains and competing patterns, interlayer arrangements and their physical properties, and the interplay with intertwined or competing electronic orders. Finally, in Section~\ref{sec:outlook}, we conclude and identify some open questions in the field.

\section{Elasticity of charge order}
\label{sec:elastic}

\subsection{Basic concepts}
\label{sec:phase}

\noindent\textbf{Modulation amplitude.} 
For a charge modulation described by a single wave vector \(\mathbf Q\), the charge density is written as
\begin{equation}
    \rho(\mathbf r)=\rho_0+A(\mathbf r)
    \cos\!\left[\mathbf Q\cdot\mathbf r+\phi(\mathbf r)\right],
    \label{eq:cdw}
\end{equation}
where \(A(\mathbf r)\) is the local modulation amplitude and \(\phi(\mathbf r)\) specifies the position of the modulation relative to a reference pattern~\cite{McMillan1975,Gruner1988}. A uniform change of \(\phi\) translates the modulation, while a spatially varying phase distorts it. The corresponding local wave vector is
\begin{equation}
    \mathbf q(\mathbf r)=\mathbf Q+\nabla\phi(\mathbf r),
    \label{eq:localq}
\end{equation}
so a phase gradient locally distorts the modulation~\cite{Fukuyama1978,Lee1978}.

\noindent\textbf{Phase rigidity.} 
When the modulation amplitude is well developed, smooth variations of the phase provide a low-energy route for CDW deformation [Fig.~\ref{fig:fig1}(a)]. The resistance of the modulation to such relative phase distortions is referred to here as its phase rigidity. Quantitatively, this rigidity is characterized by the phase stiffness \(K_{\phi}\), defined in the simplest long-wavelength description through
\begin{equation}
    F_{\mathrm{el}}
    =\frac{1}{2}K_{\phi}
    \int \mathrm{d}^{d}r\,|\nabla\phi(\mathbf r)|^2 .
    \label{eq:phasestiffness}
\end{equation}
Here, $d$ is the spatial dimensionality. And a larger \(K_{\phi}\) corresponds to a larger energy cost for spatial variations of the CDW phase and hence a more rigid modulation~\cite{McMillan1975,Brazovskii2004}.

\noindent\textbf{Spatial phase coherence.} 
Spatial coherence describes a different property. Here, it is characterized by the phase correlation function
\begin{equation}
    C_{\phi}(\mathbf r)
    =
    \left\langle
    e^{i[\phi(\mathbf r)-\phi(\mathbf 0)]}
    \right\rangle .
    \label{eq:phasecorrelation}
\end{equation}
For short-ranged phase correlations, one may write schematically
\begin{equation}
    C_{\phi}(r)\sim e^{-r/\xi_{\phi}},
    \label{eq:correlationlength}
\end{equation}
where \(\xi_{\phi}\) gives the corresponding phase-correlation length. 

The modulation amplitude, phase rigidity, and spatial phase coherence describe different but related properties of the CDW. The amplitude \(A(\mathbf r)\) measures how strongly the charge is modulated locally. Phase rigidity is the resistance of this established modulation to relative phase distortions and is quantified by the phase stiffness \(K_\phi\). Spatial phase coherence, on the other hand, describes how far a common phase relationship persists and may be characterized by a phase-correlation length \(\xi_\phi\). A larger phase stiffness generally favors longer-range coherence, but \(\xi_\phi\) also depends on disorder, thermal fluctuations, dimensionality, and other interactions. Substantial local CDW order may therefore survive even when long-range phase coherence is strongly reduced~\cite{Monceau2012,Chatterjee2015}.

This distinction becomes particularly important in a pinned CDW. The competition between disorder and phase stiffness sets the length scale over which the modulation responds coherently. This scale varies widely across materials with different pinning conditions. High-resolution X-ray scattering in NbSe$_3$ found long CDW correlation lengths in clean crystals that decreased strongly with added disorder~\cite{Sweetland1990}, whereas terahertz pump--probe scanning tunnelling microscopy in \(2H\)-NbSe$_2$ resolved collective CDW dynamics confined to the vicinity of individual pinning sites~\cite{Sheng2024}. The pinning problem is therefore closely tied to the balance between phase rigidity and disorder, which determines the spatial scale over which the CDW responds collectively.

\subsection{Collective pinning in quasi-1D CDW systems}
\label{sec:pinning}
\label{sec:strain}
\label{sec:transport}
\label{sec:sliding}

The conventional picture of CDW pinning is best established in bulk quasi-one-dimensional conductors. In the weak-pinning limit of the Fukuyama--Lee--Rice (FLR) framework, an individual impurity produces only a small phase distortion and cannot pin the CDW independently~\cite{Fukuyama1978,Lee1978,Lee1979}. The modulation instead adjusts over an extended region containing many impurities. Their random pinning contributions partly cancel, while the elastic stiffness resists the resulting phase deformation. The balance between these two energies defines a characteristic collective pinning length, or more generally a collective pinning volume. The equilibrium CDW is therefore distorted by disorder but remains elastically correlated over a scale much larger than the impurity spacing.

An applied electric field provides the dynamic counterpart of collective pinning. At low fields, the pinned CDW responds mainly through elastic deformation and remains macroscopically stationary. Above a threshold field \(E_T\), sustained collective translation becomes possible~\cite{Lee1979,Gruner1988,Monceau2012}. For a uniformly sliding modulation, advancing the CDW phase by \(2\pi\) translates the pattern by one CDW wavelength \(\lambda\). The characteristic frequency of this motion is therefore
\begin{equation}
    f_0=
    \frac{|\langle\dot{\phi}\rangle|}{2\pi}
    =\frac{|v|}{\lambda},
    \label{eq:washboard}
\end{equation}
where \(v\) is the mean CDW velocity and \(\lambda=2\pi/|\mathbf Q|\) is the CDW wavelength. The collective current is consequently proportional to \(f_0\). Experimentally, nonlinear transport behavior appearing above a threshold field \(E_T\) signals CDW depinning~\cite{Monceau1976,Fleming1979}, while narrow-band noise and mode locking reveal the periodic dynamics of the sliding CDW and its synchronization with an external ac drive~\cite{Fleming1979,Gruner1981,Zettl1983,Thorne1987}. Together, these observations provide strong evidence that the nonlinear conduction above \(E_T\) is associated with collective translation of the CDW.

\begin{figure}[H]
\centerline{\includegraphics[width=1.0\textwidth]{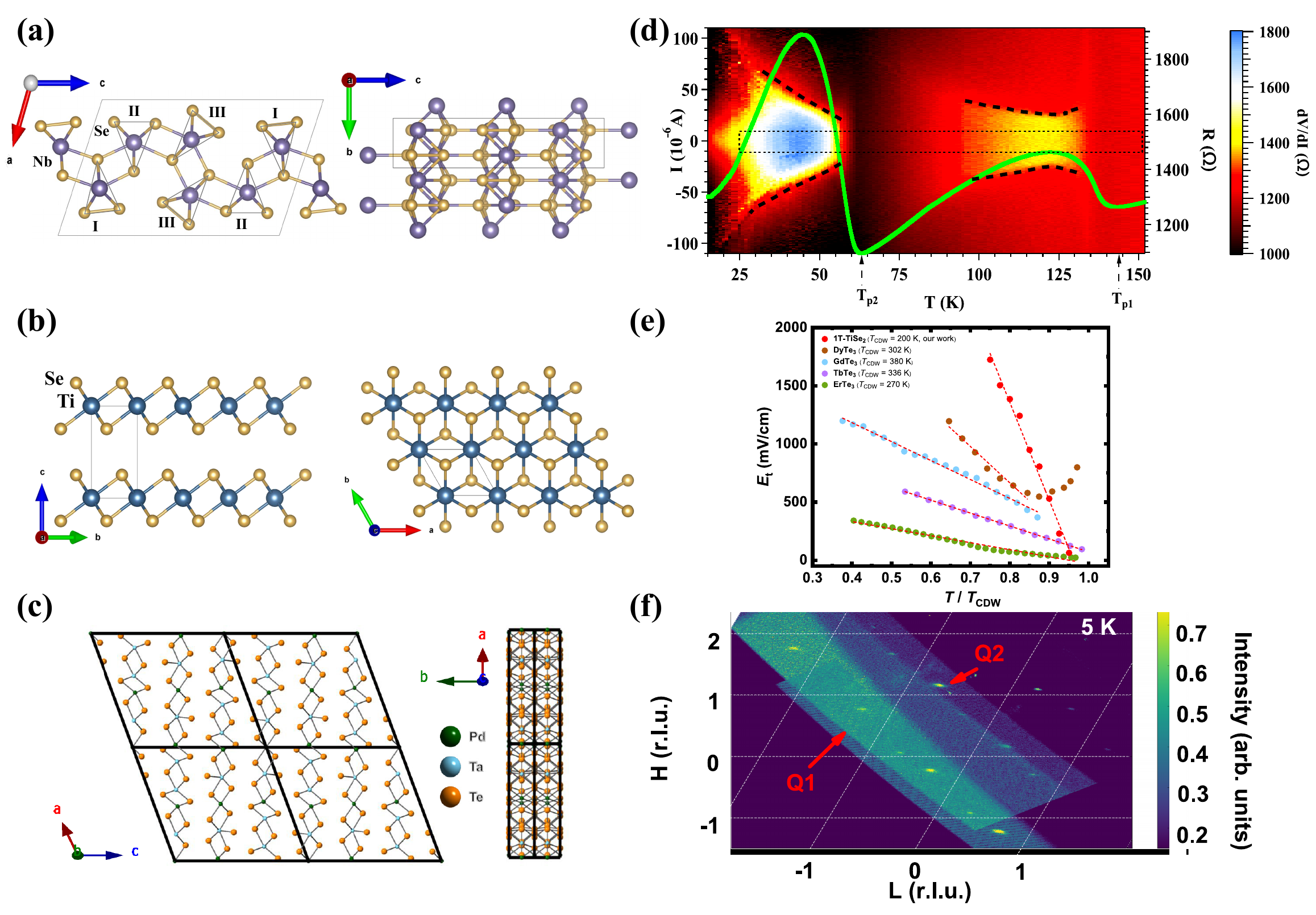}}
\caption{
Collective response and dimensionality of charge density waves.
(a,d) Crystal structure of quasi-one-dimensional NbSe$_3$ and its differential resistance $dV/dI$ (color scale) as a function of bias current and temperature.
The green curve shows $R(T)$, while the dashed lines indicate the evolution of the CDW depinning thresholds.
(b,e) Crystal structure of layered $1T$-TiSe$_2$ and temperature dependence of the depinning threshold field $E_T$, plotted against the reduced temperature $T/T_{\mathrm{CDW}}$, for $1T$-TiSe$_2$ and several rare-earth tritellurides. The dashed lines indicate approximately linear temperature dependences, in contrast to the activated behavior commonly observed in quasi-one-dimensional CDW systems.
(c,f) Crystal structure of Ta$_4$Pd$_3$Te$_{16}$ and its X-ray diffraction intensity map at $T=5$ K, showing two symmetry-related CDW wave vectors, $\mathbf Q_1\simeq(-0.20,0.21,-0.30)$ and $\mathbf Q_2\simeq(0.20,0.21,0.30)$, with components along all three crystallographic directions, illustrating the mixed-dimensional character of its charge order.
Panels (a), (b), and (e) are reproduced from Ref.~\cite{Wei2024}, panel (d) from Ref.~\cite{Shi2024}, and panels (c) and (f) from Ref.~\cite{Shi2020b} and its Supplemental Material.
}
\label{fig:dimensionality}
\end{figure}

The collective nature of the pinning becomes particularly clear when the sample dimensions are reduced. In a bulk crystal, the characteristic pinning lengths are determined internally by the balance between elasticity and disorder. Once a transverse sample dimension approaches these length scales, the CDW no longer establishes the same bulk collective-pinning configuration, and the effective pinning becomes stronger. NbSe$_3$ crystals show a pronounced increase of \(E_T\) with decreasing transverse dimensions~\cite{McCarten1989,McCarten1992}, together with crossovers between different finite-size collective-pinning regimes~\cite{Slot2004}. This effect becomes much larger in nanoscale samples. Orthorhombic TaS$_3$ nanoribbons show strongly modified depinning and greatly enhanced characteristic threshold fields~\cite{Farley2015}, while NbSe$_3$ nanoribbons likewise exhibit much larger \(E_T\) than high-quality bulk crystals~\cite{Shi2024}. The crystal structure and current--temperature differential-resistance map in Figs.~\ref{fig:dimensionality}(a,d) illustrate the quasi-one-dimensional host and the threshold response of NbSe$_3$~\cite{Shi2024}. These observations show that confinement substantially strengthens the effective pinning even while the response remains rooted in the phase elasticity of the CDW.

Disorder provides another way to tune the same balance. Within the weak collective-pinning regime, increasing the impurity concentration strengthens the random pinning potential, reduces the characteristic collective-pinning length, and raises the depinning threshold~\cite{McCarten1992,Brazovskii2004,Monceau2012}. Measurements on Nb$_{1-x}$Ti$_x$Se$_3$ showed systematic size and impurity-concentration dependences that remained consistent with weak collective pinning~\cite{DiCarlo1990}. Changes in crystal-growth conditions likewise produce large variations of \(E_T\) through changes in residual disorder~\cite{Thorne1992}. \(E_T\) therefore provides a measure of the balance between disorder and CDW elasticity.

The weak collective-pinning picture eventually becomes inadequate when an individual defect perturbs the CDW strongly enough that the phase adjusts locally around that defect. This defines the strong-pinning limit discussed in early impurity-pinning theories~\cite{Fukuyama1978,Lee1979,Brazovskii2004}. In this regime, pinning becomes more sensitive to the strength and density of individual defects, and the simple FLR picture based on averaging over many weak impurities begins to lose validity. Real crystals may contain both an extended weak-pinning background and isolated strong pinning centers. Spatially resolved measurements in NbSe$_3$, for example, show macroscopic elastic deformation together with particularly large strain localized at surface steps~\cite{Bellec2020,LeBolloch2025}. This distinction becomes especially relevant when the classical quasi-one-dimensional picture is extended to other CDW systems.

%%%%%%%%%%%%%%%% Figure 2 %%%%%%%%%%%%%%%%%%%%
%%%%%%%%%%%%%%%%%%%%%%%%%%%%%%%%%%%%%%%%%%%%%%

\subsection{Charge order beyond one dimension}
\label{sec:higherdim}

Going beyond the conventional quasi-one-dimensional picture raises two related but distinct questions. The first addresses how the charge modulation is organized and correlated relative to the chains and layers of its host crystal. The second examines how the collective pinning and sliding discussed above extend to higher-dimensional hosts. We first consider the spatial organization of the ordered state, which provides the starting point for discussing its collective dynamics.

\subsubsection{Dimensionality of the ordered modulation}
\label{sec:modulationdim}

The dimensionality of a charge ordered state is not described by a single quantity. It may refer to the directions of the modulation wave vectors, the spatial range of phase correlations, or the organization of similar patterns between neighboring chains or layers. In simple cases, these features broadly follow the dominant structural and electronic anisotropy of the host, but they are not necessarily equivalent.

NbSe$_3$ provides a useful quasi-one-dimensional reference. Its higher-temperature CDW has a modulation wave vector \(\mathbf q_1\simeq(0,0.241,0)\), in reciprocal-lattice units, directed along the conducting \(b\) axis~\cite{Fleming1984,DiCarlo1994}. The lower-temperature CDW has \(\mathbf q_2\simeq(1/2,0.260,1/2)\) and therefore contains substantial transverse components~\cite{DiCarlo1994}. The spatial correlations also evolve with temperature. X-ray measurements show increasingly important transverse CDW correlations on cooling~\cite{Sweetland1990,DiCarlo1994}, while angle-resolved photoemission spectroscopy (ARPES) reveals a crossover from predominantly one-dimensional electronic behavior at high temperature toward a three-dimensional regime at low temperature~\cite{Nicholson2017}. The directions of the modulation vectors, the phase correlations between chains, and the dimensionality of the electronic structure therefore describe related but distinct aspects of the same material.

Layered dichalcogenides provide the corresponding quasi-two-dimensional reference. Diffraction studies of \(2H\)-TaSe$_2$ resolve CDW superlattice peaks associated primarily with modulation within the basal planes~\cite{Fleming1984}. X-ray studies of \(1T\)-TaS$_2$ likewise establish an in-plane Star-of-David superstructure and its nearly commensurate variants~\cite{Tanda1984,Spijkerman1997}. The full bulk order, however, also depends on how these intralayer patterns are arranged between layers. This is especially clear in \(1T\)-TiSe$_2$, where neutron diffraction established a commensurate \(2\times2\times2\) superstructure that doubles the periodicity both within the layers and along the stacking direction~\cite{DiSalvo1976}. Thus a structurally layered host might also support a three-dimensional CDW superstructure.

Ta$_4$Pd$_3$Te$_{16}$ (TPT) brings these different aspects together in a mixed-dimensional material~\cite{Shi2020b}. Its monoclinic lattice contains several chain motifs running along \(b\), which form quasi-two-dimensional sheets perpendicular to \(c\) [Fig.~\ref{fig:dimensionality}(c)]. Macroscopically, the crystals grow as needles elongated along \(b\) and expose a natural \((-103)\) cleavage surface. These microscopic and macroscopic features give the material both quasi-one-dimensional and quasi-two-dimensional character, while its moderate transport anisotropy indicates that the electronic response is not confined to the chain direction~\cite{Helm2017}.

Bulk X-ray diffraction revealed two CDW wave vectors, \(\mathbf Q_1\simeq(-0.20,0.21,-0.30)\) and \(\mathbf Q_2\simeq(0.20,0.21,0.30)\), in reciprocal-lattice units [Fig.~\ref{fig:dimensionality}(f)]~\cite{Shi2020b}. They appear at the same transition and are related by a twofold rotation about the \(b\) axis, supporting their identification as components of a single checkerboard-like state. This differs from the two CDWs of NbSe$_3$, which develop at separate transitions and are not related by crystal symmetry. Both TPT wave vectors contain components along all three reciprocal-lattice directions, so the checkerboard-like modulation is not confined to the chain-containing sheets. TPT is therefore a dimensional hybrid. Its chain-like structural elements, symmetry-related two-component charge pattern, and modulation across the structural sheets point to different effective dimensionalities. Care is therefore needed when assigning a dimensional label to a CDW material. The host morphology, modulation geometry, interchain or interlayer coherence, and dimensionality of the full bulk superstructure should be specified.

\subsubsection{Collective dynamics of higher-dimensional CDWs}
\label{sec:higherdimdynamics}

The spatial dimensionality of the ordered superstructure does not by itself determine the character of its driven response. Most of the classical depinning and sliding phenomenology was established in quasi-one-dimensional conductors, where the modulation and collective-motion directions are largely fixed by the chain axis. In higher-dimensional hosts, the modulation may deform along additional directions, couple between layers, or contain several nonparallel components. Layered materials therefore provide a natural test of which features of the quasi-one-dimensional sliding picture remain applicable.

Rare-earth tritellurides provided some of the earliest evidence that collective CDW motion survives in a layered host. Nonlinear conduction and radio-frequency interference effects in DyTe$_3$ support the identification of a sliding contribution~\cite{Sinchenko2012a}. Measurements on TbTe$_3$ and GdTe$_3$ further showed that the nonlinear response appears along the modulation direction but is absent in the perpendicular in-plane direction~\cite{Sinchenko2014}. Thus, a quasi-two-dimensional host may still support strongly directional collective motion. Coherent X-ray diffraction on TbTe$_3$ also revealed a current-induced deformation and reorientation of the CDW near the transport threshold~\cite{LeBolloch2016}.

The comparison of layered \(1T\)-TiSe$_2$ [Fig.~\ref{fig:dimensionality}(b)] with quasi-one-dimensional NbSe$_3$ [Fig.~\ref{fig:dimensionality}(a)] provides another test of this extension~\cite{Wei2024}. Nonlinear differential transport and electrical noise identify threshold dynamics associated with CDW depinning and sliding in $1T$-TiSe$_2$. The threshold behavior, however, differs substantially. In NbSe$_3$, \(E_T(T)\) follows the activated temperature dependence associated with the weak-pinning FLR regime. In \(1T\)-TiSe$_2$, \(E_T(T)\) is approximately linear in temperature, similar to the behavior reported in several \(R\)Te$_3$ compounds, as compared in Fig.~\ref{fig:dimensionality}(e)~\cite{Wei2024}. The absolute threshold field is also much larger in \(1T\)-TiSe$_2$.

These differences suggest that extending collective sliding to higher-dimensional systems involves more than applying the weak-pinning FLR picture unchanged. The large threshold and linear \(E_T(T)\) in 1T-TiSe$_2$ were interpreted as being more consistent with a stronger-pinning regime, where a well-defined FLR collective-pinning length is no longer the appropriate description~\cite{Wei2024}. Dimensionality alone, however, does not determine the pinning regime. Commensurability, microscopic defect potentials, screening, phase stiffness, and the detailed structure of the CDW also differ among these materials. These measurements of \(E_T(T)\) therefore establish a systematic difference between the familiar quasi-one-dimensional weak-pinning behavior and that found in several layered CDW systems, while the microscopic origin of this difference remains open.

Additional complexity may arise when several nonparallel CDW components coexist. In ErTe$_3$, the collective contribution associated with the lower-temperature CDW is much smaller than that of the perpendicular modulation established at higher temperature, an effect attributed to coupling between the two CDWs~\cite{Sinchenko2016}. More recent measurements on strained TbTe$_3$ report a reduced sliding threshold when two CDW orientations coexist~\cite{GalloFrantz2026}. In such systems, the relevant collective coordinate is no longer simply the translation of a single modulation, because motion of one component occurs in the presence of another ordered component.

\section{Plasticity of charge order}
\label{sec:plastic}

\subsection{Basic concepts}
\label{sec:slips}

The phase-only description introduced in Section~\ref{sec:phase} remains applicable when the CDW undergoes substantial compression, dilation, or shear, provided that its amplitude remains finite and the phase varies continuously. A different class of processes becomes necessary when relaxation requires the modulation to change its phase winding or to create or terminate wavefronts. Phase slips and dislocations provide elementary pathways for such changes~\cite{Coppersmith1990,Brazovskii2004}. These processes provide the basic mechanisms for plasticity of the CDW superstructure.

%%%%%%%%%%%%%%%% Figure 3 %%%%%%%%%%%%%%%%%%%%
\begin{figure}[H]
\centerline{\includegraphics[width=1.0\textwidth]{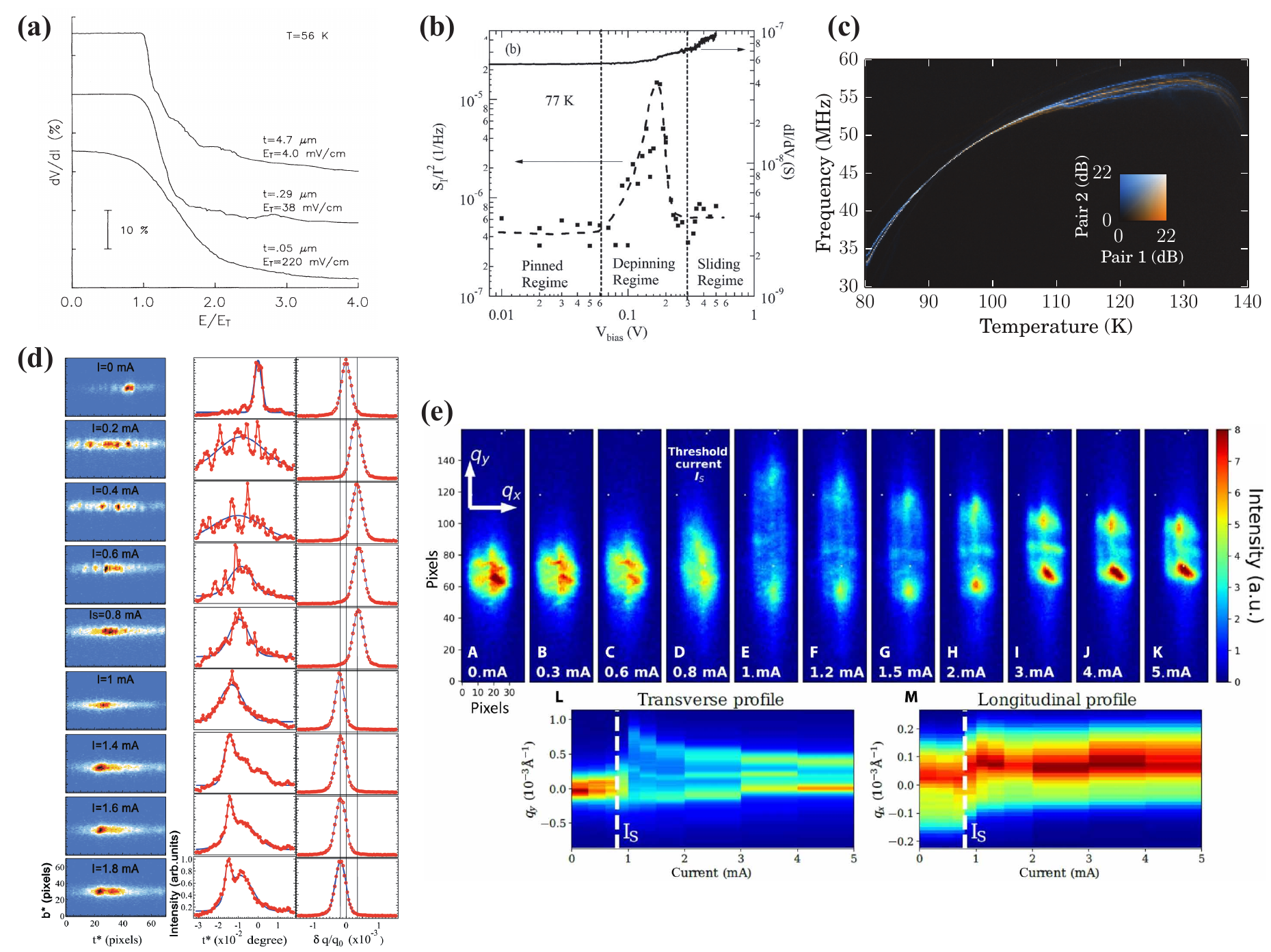}}
\caption{
Experimental signatures of creep, plastic relaxation, and collective dynamics in pinned and sliding CDWs.
(a) Differential resistance $dV/dI$ as a function of normalized electric field $E/E_T$ in NbSe$_3$ crystals of different thicknesses at $T=56$ K. The increasingly rounded depinning threshold in thinner crystals was interpreted as evidence for thermally assisted creep~\cite{McCarten1991}.
(b) Normalized broadband current noise $S_I/I^2$ at 1 Hz (symbols) and differential conductance $dI/dV$ (solid line) in an orthorhombic TaS$_3$ nanoribbon at 77 K. The pronounced noise maximum near depinning was attributed to intermittent phase slips
~\cite{Farley2015}.
(c) Frequency spectra of CDW voltage oscillations in sliding NbSe$_3$, measured at two spatially separated contact pairs as a function of temperature. The splitting and broadening of spectral peaks upon warming reveal a loss of coherence in the collective motion~\cite{Geil2014}.
(d) Coherent X-ray diffraction patterns and their transverse and longitudinal profiles in NbSe$_3$ at $T=120$ K under different applied currents. Speckles observed below the depinning threshold ($I_s=0.8$ mA) were interpreted as signatures of dislocation-mediated creep, while their disappearance during sliding reflects motional reorganization~\cite{Pinsolle2012}.
(e) X-ray free-electron-laser (XFEL) diffraction patterns of the CDW satellite reflection in NbSe$_3$ at $T=100$ K with increasing current. The transverse diffraction profile broadens toward the depinning threshold ($I_s=0.8$ mA) and narrows again at higher currents, while a longitudinal wave-vector shift develops above threshold. These changes reveal the evolution of transverse shear and longitudinal deformation across depinning~\cite{LeBolloch2025}.
}
\label{fig:plasticity}
\end{figure}
%%%%%%%%%%%%%%%%%%%%%%%%%%%%%%%%%%%%%%%%%%%%%%

For a single CDW component, the local order parameter is written as
\begin{equation}
    \Psi(\mathbf r,t)
    =
    A(\mathbf r,t)e^{\mathrm{i}\phi(\mathbf r,t)}.
\end{equation}
The physical density also contains the reference phase \(\mathbf Q\cdot\mathbf r\), as in Eq.~\eqref{eq:cdw}. Surfaces of constant \(\mathbf Q\cdot\mathbf r+\phi\) define CDW wavefronts. When \(A\) remains finite and \(\phi\) varies continuously, these wavefronts change their spacing, bend, or shift relative to one another without being created or terminated. A strongly deformed CDW therefore remains within the elastic description. Plastic rearrangement becomes possible when the system accesses configurations outside this continuous phase-only description.\par\bigskip

\noindent\textbf{Phase slips.} 
A phase slip is a localized event that changes the accumulated phase by an integer multiple of \(2\pi\). In a one-dimensional segment with constrained boundary phases, an elementary phase slip inserts or removes one modulation period between the boundaries. This change requires the amplitude to vanish locally, allowing the phase to become undefined during the event~\cite{Gorkov1984}. The amplitude subsequently recovers, and the surrounding modulation readjusts to the changed number of wavefronts. The event has a finite duration, while the associated redistribution of strain extends over a larger region and continues after the local amplitude has recovered~\cite{Artemenko2003}.

\noindent\textbf{Dislocation.}
A dislocation is a spatial defect of the CDW, characterized by a nonzero phase winding around its core:
\begin{equation}
    \oint_{\mathcal C}\nabla\phi\cdot
    \mathrm d\boldsymbol{\ell}
    =2\pi m,
    \qquad m\in\mathbb Z,
    \label{eq:dislocationwind}
\end{equation}
where \(\mathcal C\) is a closed contour around the core. \(m\) measures the net winding enclosed by the contour and is zero if the contour can be contracted to a point through a region with nonzero amplitude. A nonzero winding therefore identifies a singularity, where the amplitude of the corresponding CDW component vanishes and its phase is undefined~\cite{Monceau2012}. The defect belongs to the CDW superstructure and does not necessarily coincide with a dislocation of the underlying atomic lattice. For a simple unidirectional modulation, an elementary dislocation corresponds to a displacement mismatch of one CDW period when the modulation is traced around its core. An edge component inserts or removes a wavefront and is associated with compression or dilation of the modulation [Fig.~\ref{fig:fig1}(b)]. A screw component twists the wavefronts and is more closely associated with shear. Dislocation lines in an anisotropic crystal may contain both edge and screw components~\cite{LeBolloch2005}.

The connection between phase slips and dislocations depends on the spatial extent of the ordered state. In a sufficiently narrow channel, a phase-slip center transiently suppresses the amplitude across a local cross-section. In two dimensions, a dislocation is a point defect that changes the accumulated phase along a reference path as it moves across that path. In three dimensions, dislocations form lines or loops, and their motion inserts or removes portions of a CDW wavefront~\cite{Gorkov1984,Brazovskii2000}. Phase slippage therefore occurs without suppressing the amplitude simultaneously across the entire sample cross-section. This distinction is relevant even in electronically quasi-one-dimensional conductors, where coupling between chains establishes an extended ordered state. A phase slip describes the dynamical change in accumulated phase, while a dislocation is the spatial object that carries this change through the modulation.

Both defect creation and subsequent motion influence the relaxation rate. Nucleating a dislocation requires energy to suppress the amplitude within its core and deform the surrounding CDW. Stored strain lowers this barrier, making the process accessible through thermal activation or a sufficiently large applied stress~\cite{Ramakrishna1992}. An existing dislocation does not require the same nucleation step, but its motion may be hindered by impurities, lattice discreteness, or boundaries~\cite{Brazovskii2004,Brazovskii2000}. A dislocation may therefore remain pinned for a long time or move intermittently between different positions. The presence of defects and their ability to relax strain are consequently separate properties of the CDW. The following subsections examine how these processes change the phase configuration, first within the nominally pinned state and then near and above depinning.

\subsection{Pinned state -- Creep, slow relaxation and memory}
\label{sec:pinned-dynamics}
In a pinned CDW, an applied perturbation may induce either elastic deformation or plastic relaxation. In the elastic regime, the phase field deforms continuously and returns to its original configuration when the perturbation is removed. Plastic relaxation, by contrast, involves irreversible changes in the phase configuration that cannot be recovered through elastic deformation alone. The phase slips and dislocations discussed in the preceding section provide important mechanisms for such relaxation. The nucleation or motion of these defects allows different regions of the CDW to adjust their relative phases and release accumulated strain, leaving a new metastable phase arrangement. Such plastic rearrangements may occur locally and intermittently, while the surrounding CDW continues to respond elastically. In the following, we examine relaxation processes in the pinned state, including thermally activated creep, internal fluctuations, and the development of metastability and memory, with particular attention to the role of plastic rearrangements.

At finite temperature, transitions between metastable configurations typically occur through thermally activated processes. For an energy barrier $U$, the characteristic waiting time is approximately $\tau=\tau_0\exp[U/(k_{\mathrm B}T)]$, where $\tau_0$ is an attempt time. Different local pinning environments produce a distribution of barriers and a broad range of relaxation times. Early dielectric measurements on blue bronze, K$_{0.3}$MoO$_3$, revealed stretched-exponential polarization relaxation over many decades in time~\cite{Kriza1986}. In orthorhombic TaS$_3$, dielectric spectroscopy subsequently revealed broad relaxation-time distributions and distinct slow and fast relaxation branches at low temperatures~\cite{Nad1995}. These observations suggest that pinned CDW relaxation involves a broad spectrum of energy barriers and relaxation times instead of a single activation barrier. Similar behavior is familiar from spin glasses~\cite{Weissman1993}, where slow relaxation has been described either in terms of thermally activated droplet excitations over increasing length scales~\cite{Fisher1988a} or through a hierarchical organization of metastable states~\cite{Bouchaud1995,Lefloch1992}.\par\bigskip

\noindent\textbf{Electrical signatures of creep, relaxation, and memory.} 
Creep, internal relaxation, and memory leave signatures in the conduction, polarization, and fluctuations of a pinned CDW. An applied electric field biases activated relaxation processes and produces slow CDW motion below the nominal depinning threshold, commonly referred to as creep. Thermally assisted depinning was proposed to account for the increasingly rounded threshold in thinner NbSe$_3$ crystals near the Peierls transition, as illustrated in Fig.~\ref{fig:plasticity}(a)~\cite{McCarten1991}. In orthorhombic TaS$_3$, subthreshold nonlinear conduction was interpreted as thermally activated creep, with a crossover toward quantum creep proposed at lower temperatures~\cite{ZaitsevZotov1993}. Further experiments demonstrated the importance of individual strong-pinning centers in the low-temperature creep regime~\cite{ZaitsevZotov1997a}. In NbSe$_3$, Lemay \textit{et al.} identified a regime in which CDW motion was limited by thermally activated phase advance past individual impurities, while elastic collective dynamics remained important on longer length scales~\cite{Lemay1999}. These transport measurements reveal a finite collective response below the nominal depinning threshold, but leave open whether the motion is elastic or involves plastic rearrangements.

Electrical noise provides a complementary probe of internal dynamics that may be difficult to resolve in average transport measurements. Broadband noise and perturbation-response experiments on TaS$_3$ revealed the importance of fluctuating CDW configurations~\cite{Marley1992,Marley1994a}. In NbSe$_3$, individual two-state and multistate fluctuators were identified through noise spectroscopy. Although primarily studied in the sliding regime, some of these fluctuators continued to exhibit finite transition rates after the CDW returned to the pinned state~\cite{Bloom1993}. In NbSe$_3$ nanoribbons, broadband resistance noise showed a nonmonotonic electric-field dependence in the regime where the CDW was expected to remain pinned~\cite{Shi2024}. This behavior was attributed to thermally activated phase-slip events enhanced by confinement. The temperature and frequency dependences were partly described by the Dutta--Horn relation, consistent with a distribution of activation barriers. Deviations from this description suggested contributions from other fluctuation mechanisms. These measurements thus reveal internal dynamics below the sliding threshold~\cite{Shi2024}.

The electrical response of a pinned CDW also depends on its driving history. Early experiments on TaS$_3$ reported electrical and thermal memory associated with the relaxation of CDW deformations~\cite{Mihaly1984}. In blue bronze, Fleming \textit{et al.} observed pulse-duration memory, in which transient oscillations during an electrical pulse depended on the duration of the preceding pulse~\cite{Fleming1986a}. Although the memory is read out during renewed CDW motion, the information is retained in the pinned state between pulses. Subsequent experiments on NbSe$_3$ investigated how the stored information could be modified or erased by alternating bias~\cite{Hardner1992}. Related history-dependent electrical responses also occur in higher-dimensional charge order. In 1T-TaS$_2$, optical or electrical pulses induce a metastable metallic hidden state, and its subsequent relaxation toward the insulating state has been tracked through resistance measurements. The relaxation proceeded through intermediate metastable states and showed a strong dependence on temperature and substrate-induced strain~\cite{Vaskivskyi2015}. The mechanism differs from conventional creep in quasi-one-dimensional CDWs, but the resistance traces the persistence and eventual relaxation of a state prepared by an external perturbation.

\noindent\textbf{Phase deformation and strain relaxation.}
While electrical measurements reveal creep, fluctuations, and memory, they generally provide indirect information about changes in the CDW phase configuration. Complementary local and global probes reveal signatures of these changes more directly, including deformation of the CDW superlattice, phase variations, and defects. In NbSe$_3$, local phase displacements induced by an applied electric field were probed by $^{93}$Nb NMR spin-echo measurements~\cite{Suh2008}. The polarization remained approximately linear and reversible for fields up to at least $0.96E_T$, despite a broad distribution of local phase displacements extending to about $60^\circ$ near the threshold~\cite{Suh2008}. Substantial local phase deformation may therefore remain reversible even close to depinning.

Both the spatial deformation of the CDW and its relaxation in time are also accessible to X-ray diffraction. In NbSe$_3$, speckled satellite profiles below depinning were resolved by coherent X-ray diffraction and interpreted as signatures of dislocation-mediated creep. Motional ordering followed at higher driving currents [Fig.~\ref{fig:plasticity}(d)]~\cite{Pinsolle2012}. These observations support a contribution from local plastic rearrangements to creep, in addition to smooth elastic deformation. After sliding was stopped, relaxation of the transverse CDW structure was resolved by time-resolved X-ray scattering~\cite{Ringland1999}. The current-induced longitudinal strain also relaxed nonuniformly with a stretched-exponential time dependence, as shown by spatially resolved measurements~\cite{Rideau2000}. The accumulated strain may therefore persist for considerable times after the drive is removed.

CDW deformation and relaxation also affect the mechanical response of the crystal through coupling between the charge modulation and the underlying lattice. Measurements of the dynamic elastic moduli and internal friction of TaS$_3$ and NbSe$_3$ revealed frequency-dependent relaxation below the depinning threshold~\cite{Xu1992}. In TaS$_3$, the sample length was found to depend on the applied electric field and its history, reflecting the persistence of metastable CDW configurations~\cite{Hoen1992}. Hysteresis in thermal expansion further reflects the coupling between CDW deformation and the underlying lattice~\cite{Golovnya2002}. CDW strain and its preparation history therefore leave signatures in the macroscopic mechanical response of the crystal.

\noindent\textbf{Low-energy excitations.} 
Low-energy excitations and energy stored in slowly relaxing CDW phase arrangements are probed by low-temperature calorimetry. In orthorhombic TaS$_3$, an excess specific-heat contribution beyond the conventional phonon background was observed between 0.08 and 8 K, following approximately $C_{\mathrm{ex}}\propto T^{0.32}$ below 2 K~\cite{Biljakovic1989}. Similar behavior was found in NbSe$_3$, where measurements between 0.1 and 7 K identified an additional contribution varying as $T^{0.74}$, distinct from the phonon and electronic terms~\cite{Biljakovic1991a}. Excess low-temperature specific heat was also reported in other quasi-one-dimensional CDW compounds, including (TaSe$_4$)$_2$I and blue bronze~\cite{Lasjaunias1991}. These contributions were attributed to low-energy excitations associated with metastable CDW configurations, suggesting that the pinned state contains additional degrees of freedom beyond conventional lattice vibrations and electronic excitations.

The dynamics of these low-energy excitations were investigated by monitoring the temperature response following heat pulses. The energy relaxation was nonexponential, with stretched-exponential behavior and pronounced aging effects~\cite{Biljakovic1989a}. The measured specific heat also depended strongly on the duration of the thermal perturbation. Extending the measurement time allowed progressively slower degrees of freedom to contribute. At 0.1 K, the time required to approach equilibrium reached approximately $10^5$ s, with the corresponding specific heat nearly an order of magnitude larger than that measured using short heat pulses~\cite{Monceau1994}. Further measurements on TaS$_3$ and NbSe$_3$ below 0.5 K revealed an evolution from nonequilibrium relaxation toward a thermally activated long-time response as the samples were allowed to age~\cite{Biljakovic1991}. The energy stored in a pinned CDW may thus relax over exceptionally long time scales, making the experimentally accessible specific heat dependent on the equilibration time.\par\bigskip

The observations discussed above reveal different aspects of relaxation and history dependence in pinned CDWs, but do not always identify the underlying microscopic processes. Pulse-duration memory provides a useful example. Although the electrical response retains information about previous driving, it is less clear how this information is stored in the CDW phase configuration. Coppersmith and Littlewood reproduced the memory effect using a deformable-CDW model, in which metastable phase configurations could retain the driving history without explicitly introducing dislocations~\cite{Coppersmith1987}. However, subsequent measurements on NbSe$_3$ revealed important differences between the observed memory and numerical simulations based on elastic phase organization, particularly in weakly pinned samples~\cite{Jones2000}. Gill proposed an alternative description involving dislocations and phase slips, which allow different portions of the CDW to accommodate relative motion~\cite{Gill2001}. These studies therefore illustrate memory effects compatible with different relaxation mechanisms.

Calorimetric relaxation poses a similar interpretive problem. Excess specific heat and aging reveal low-energy excitations and exceptionally slow relaxation, but do not directly identify the CDW phase arrangements involved. The long-time energy relaxation in TaS$_3$ and NbSe$_3$ was interpreted in terms of dynamics involving CDW dislocations~\cite{Biljakovic1991}, although other metastable phase configurations may also contribute. A broad relaxation spectrum is therefore compatible with both elastic and defect-mediated processes.

Normal-carrier screening also influences the relaxation times inferred from experiments. CDW phase deformations involve charge redistribution, particularly when the modulation is compressed or expanded along its wave vector. When normal carriers are sufficiently mobile, they screen the resulting charge imbalance, reducing the electrostatic cost of the deformation and allowing CDW polarization to relax. As the normal-carrier density and conductivity decrease upon cooling in semiconducting CDW systems, screening becomes less effective and the relaxation slows down. Dielectric measurements on (TaSe$_4$)$_2$I showed that the CDW relaxation time increases upon cooling with essentially the same temperature dependence as the normal-carrier resistivity~\cite{Cava1986}. This correspondence was explained by models in which normal-carrier screening governs the dielectric relaxation of pinned CDWs~\cite{Tucker1986,Littlewood1987}. An experimentally inferred relaxation time or activation energy may, therefore, reflect normal-carrier screening dynamics, as well as barriers for creating or moving CDW defects.

\subsection{Sliding state -- Plastic depinning and driven reorganization} 
\label{sec:driven-plasticity}

The localized relaxation processes discussed above also occur during sustained CDW sliding. In an idealized elastic sliding state, different regions of the CDW remain coupled and move at the same average velocity. In practice, however, neighboring regions tend to move at different velocities, causing strain to accumulate between them. Phase slips and dislocation motion release this strain, allowing sustained relative motion and giving rise to plastic flow. Such rearrangements do not necessarily occur uniformly throughout the sample. Some regions undergo repeated strain relaxation while others continue to slide coherently. Electrical and structural measurements provide complementary information on how this nonuniform motion develops and evolves with increasing drive.\par\bigskip

\noindent\textbf{Electrical signatures of depinning and sliding.} 
Near the depinning threshold, electrical transport and noise measurements reveal how nonuniform pinning and confinement affect the onset of collective motion. In NbSe$_3$, the depinning threshold was found to depend strongly on crystal thickness~\cite{McCarten1989}. In crystals with a single thickness step, the two regions depinned together for small thickness differences but separately for larger differences. In the latter case, the more weakly pinned region moved first. This change was attributed to the development of plastic shear between the two regions~\cite{ONeill2004}. Earlier noise measurements on stepped NbSe$_3$ crystals also revealed enhanced broadband fluctuations and complicated narrow-band spectra, which were associated with velocity shear and phase slips~\cite{Maher1991,McCarten1992}. In orthorhombic TaS$_3$ nanoribbons, broadened depinning and a peak in normalized broadband noise were interpreted as evidence for intermittent phase slips enhanced by confinement [Fig.~\ref{fig:plasticity}(b)]~\cite{Farley2015}. Together, these experiments indicate that phase-slip-mediated strain relaxation becomes important when different regions cannot maintain common motion during depinning. This physical picture is consistent with theoretical work showing that the inclusion of phase slips alters the character of depinning relative to a purely elastic phase-field model~\cite{Coppersmith1990}.

Plastic relaxation is not limited to the nonuniform depinning discussed above. Even when much of the CDW slides coherently, phase slips near the electrical contacts accommodate the conversion between normal-carrier and collective CDW currents. This conversion has been described in terms of the nucleation and motion of dislocation loops, which insert or remove CDW wavefronts and release the accumulated strain~\cite{Brazovskii2000}. In NbSe$_3$, transport measurements established the connection between current conversion and phase-slip dynamics~\cite{Maher1992,Maher1995}. Spatially resolved measurements revealed the distribution of phase slips and the accompanying CDW strain near the contacts~\cite{Adelman1996,Lemay1998}. Interestingly, the phase-slip rate was found to be higher farther from the electrode even at the same local CDW strain, suggesting that dislocation motion also contributes to the phase-slip process~\cite{Lemay1998}. The temporal development of plastic relaxation was further examined through position-dependent CDW velocity measurements. Following reversals of the driving field, an initial elastic response near the contacts was followed by an abrupt broadening of the velocity spectrum, attributed to the onset of phase slips~\cite{Geil2015}.

Once sustained sliding is established, an important question is whether different regions of the CDW move together or exhibit partly independent dynamics. In NbSe$_3$, local voltage measurements revealed domain-like structures in the correlations between sliding velocities~\cite{Brown1985}. Spatial noise-correlation measurements further showed that fluctuations remained correlated over distances of at least 500 $\mu$m, with abrupt changes in the correlations across macroscopic crystal defects~\cite{Lemay2001}. The directional dependence of correlated motion was examined through spatially resolved voltage oscillations, which provided longitudinal and transverse velocity correlations~\cite{Geil2014}. The spectra in Fig.~\ref{fig:plasticity}(c) broaden and split upon warming, indicating that different regions no longer maintain a common sliding velocity~\cite{Geil2014}. These experiments reveal spatially extended correlations in the moving CDW, while showing how defects and direction affect the coupling between different regions.

The evolution toward more temporally correlated sliding with increasing dc drive is reflected in the combined behavior of broadband fluctuations and narrow-band oscillations. In NbSe$_3$, the narrow-band linewidth was found to be dominated by slow frequency fluctuations and to scale with the broadband-noise amplitude~\cite{Bhattacharya1987}. Broadband noise and narrow-band frequency fluctuations also exhibited strong correlations, including common switching events, in simultaneous measurements~\cite{Bloom1994}. These observations connect irregular fluctuations to the temporal stability of periodic collective motion. In NbSe$_3$ nanowires, normalized noise associated with the collective current decreased as the bias increased beyond depinning~\cite{Ghosh2024}. In the blue bronzes K$_{0.3}$MoO$_3$ and Rb$_{0.3}$MoO$_3$, propagating voltage pulses became more frequent and merged into narrow-band oscillations as the electric field increased, indicating an evolution toward periodic motion. This behavior was interpreted in terms of moving CDW dislocations~\cite{Csiba1989}. Together, these observations support an evolution from intermittent dynamics toward more temporally coherent sliding. This reorganization does not necessarily eliminate plastic processes, since defect-mediated motion itself may become more regularly organized.

\noindent\textbf{Phase deformation and driven reorganization.}
Across depinning, CDW strain develops and is redistributed as collective motion begins. Diffraction measurements reveal this evolution through changes in the CDW superlattice and its local phase configuration. In NbSe$_3$, longitudinal wave-vector shifts near the electrical contacts were resolved by diffraction, consistent with strain associated with conversion between normal and collective currents~\cite{DiCarlo1993,Requardt1998}. Comparable distortions were observed around structural defects and regions where X-ray irradiation had locally increased the pinning strength~\cite{Rideau2001}. Spatially unequal pinning also generates shear. In crystals with a longitudinal thickness step, wave-vector rotations associated with the relative displacement of differently pinned regions were resolved by microdiffraction~\cite{Isakovic2006}. Extended transverse deformation constrained by pinning at the lateral surfaces was also resolved by spatial mapping~\cite{Bellec2020}. These constraints remain important after sliding begins. Phase reconstruction from X-ray free-electron-laser diffraction showed that shear accumulated below threshold and relaxed as longitudinal deformation developed above threshold, while strain remained concentrated at surface steps [Fig.~\ref{fig:plasticity}(e)]~\cite{LeBolloch2025}.

The redistribution of strain across depinning is accompanied by changes in the spatial correlations of the CDW, which continue to evolve as the drive increases. In NbSe$_3$, diffraction topography revealed shear just above depinning and a recovery of transverse correlations at higher fields~\cite{Li1999}. Coherent diffraction provided a connection to defect activity, distinguishing dislocation-mediated creep from motional ordering during flow, while phase slippage persisted at a strong extrinsic defect~\cite{Pinsolle2012}. Driven reorganization was also observed in quasi-two-dimensional TbTe$_3$, where sliding was accompanied by rotation of the CDW wave vector and motional reordering~\cite{LeBolloch2016}. The recovery of spatial correlations is nevertheless direction dependent and does not necessarily persist throughout the accessible range of drive. In NbSe$_3$, increased longitudinal correlations were reported alongside reduced transverse correlations upon sliding~\cite{Danneau2002}. Other measurements found transverse diffraction profiles that remained broader than those of the pinned state over a substantial range of sliding currents~\cite{Ringland2000}. Recovery from a strongly sheared near-threshold state may occur without restoring the correlations of the pinned state. A nonmonotonic evolution was observed in K$_{0.3}$MoO$_3$, where narrowing of a CDW satellite peak above depinning was followed by renewed broadening and reduced intensity at higher applied voltages~\cite{Du2006}. Combined electrical and diffraction measurements further distinguish structural reorganization from changes in collective velocity. In NbSe$_3$, a study combining transport, narrow-band noise, and diffraction found that an abrupt transition to high-velocity sliding was not accompanied by an abrupt change in transverse correlations. Coherent oscillations were present in both the low- and high-velocity regimes~\cite{Lemay1999}.\par\bigskip

The experiments above show that increasing drive often strengthens the temporal coherence of CDW motion and, in some cases, improves its spatial correlations, but they do not by themselves identify the mechanism of this reorganization. One general idea, developed for driven vortex lattices, is that faster motion reduces the effective influence of quenched disorder, favoring a more ordered moving state~\cite{Koshelev1994}. For CDWs, this evolution also depends on phase-slip events and on the creation, motion, and annihilation of dislocations. Simulations allowing both amplitude and phase variations found that the defect density first increased and then decreased with drive, with plastic motion concentrated in channels of moving dislocations~\cite{Karttunen1999}. Depending on disorder and dimensionality, theoretical studies predict transitions or crossovers from plastic sliding to states with more regular temporal motion and stronger spatial correlations~\cite{Balents1995,Chen1996,Vinokur1997}. Such a reorganized moving state does not necessarily become defect free. Localized phase slips may remain near contacts or strong pinning sites even when the motion through much of the sample becomes more coherent.

Identifying this driven reorganization experimentally requires more than following an integrated diffraction peak width. The contrasting diffraction patterns in Figs.~\ref{fig:plasticity}(d,e) illustrate the need to distinguish localized phase irregularities from the contribution of smoothly varying strain~\cite{Pinsolle2012,LeBolloch2025}. Smooth wavefront curvature and spatially varying strain also broaden the diffraction profile. Peak narrowing may therefore reflect strain relaxation without a reduction in defect density or restoration of long-range order~\cite{LeBolloch2025}. Differences in sample dimensions, defect distributions, and measurement conditions may affect diffraction patterns as well. The ambiguity in relating peak narrowing to spatial order also underlies the earlier debate over the interpretation of motional-ordering measurements~\cite{Thorne2003,Danneau2003}. The nonmonotonic diffraction response observed at higher drive~\cite{Du2006} further raises the question of whether the reorganized moving state remains stable. Renewed plasticity within an intact CDW must be distinguished from suppression of the charge modulation itself, which was proposed to explain high-current transport anomalies in NbSe$_3$ and TaS$_3$~\cite{Sinchenko2002}, as well as from Joule heating. Understanding the high-drive state therefore requires complementary information about phase coherence, the CDW amplitude or gap, and the actual sample temperature.

A possible approach to understanding the high-drive state is to use non-Gaussian second-spectrum measurements, which probe higher-order and long-range temporal correlations~\cite{Seidler1996a,Shi2016}. In a sliding CDW, the drive dependence of the second spectrum would reveal how correlations in the collective phase advance evolve during driven reorganization. Despite early evidence for non-Gaussian fluctuations in CDW materials~\cite{Bloom1993,Bloom1994a,Marley1994a,Weissman1996}, second-spectrum measurements of these systems remain largely unexplored. Such non-Gaussian signals, however, should be interpreted with caution, since they may also arise from correlated phase slips, dislocation rearrangements, or current redistribution among different conducting paths~\cite{Seidler1996}. Comparison with narrow-band frequency fluctuations, spatially resolved velocity correlations, and diffraction would be needed to help identify the dominant origin of the non-Gaussian response.  

\section{Spatial organization of charge order}
\label{sec:textures}

\subsection{Basic concepts}
\label{sec:spatial-basics}

Sections~\ref{sec:elastic} and~\ref{sec:plastic} have described how an established charge modulation responds to perturbations through elastic deformation, phase slips, and dislocations. These responses are closely connected to the spatial organization of charge order, which is also shaped by competing equilibrium constraints. Spatial variations of the CDW phase may form solitons and discommensurations, while different phase alignments and modulation patterns give rise to domains and domain walls [Fig.~\ref{fig:fig1}(c)]. In this section, we introduce these basic concepts and establish their connections to the elasticity and plasticity discussed in the preceding sections.\par\bigskip

\noindent\textbf{Phase solitons.}
The phase field introduced in Section~\ref{sec:phase} describes the position of a CDW relative to a reference modulation. Its smooth spatial variation produces the elastic deformation discussed in Section~\ref{sec:elastic}. When lattice commensurability favors a discrete set of phase alignments, a change between neighboring alignments may become concentrated within a finite region~\cite{McMillan1976}.

Such localized phase changes form phase solitons, across which the CDW phase varies continuously between two preferred values. In the simple case of $M$ equivalent positions of the CDW modulation relative to the atomic lattice, an elementary soliton carries a phase increment of $2\pi/M$. The phase change extends over a finite region, while the modulation amplitude may remain finite. Phase stiffness favors a gradual change, whereas lattice locking favors the preferred phases on either side. Their competition determines the characteristic width of the soliton. One should therefore be cautious when identifying a phase soliton, since simply observing a local phase shift is not enough~\cite{McMillan1976,Kim2012}.

A periodic arrangement of phase solitons is called a soliton lattice, which may be stationary or moving. In IrTe$_2$, scanning tunnelling microscopy (STM) observations of a periodic charge modulation have been discussed as a possible example of a stationary soliton lattice~\cite{Hsu2013,Kim2014}. In sliding K$_{0.3}$MoO$_3$, current-dependent long-period satellites were resolved by coherent X-ray diffraction and interpreted in terms of a driven soliton lattice~\cite{Jacques2012,RojoBravo2016}. The motion of an existing soliton involves a continuous change of the CDW phase and does not itself constitute a phase-slip event.

\noindent\textbf{Discommensurations.}
A phase soliton is called a discommensuration when it accommodates the mismatch between the periodicity preferred by the CDW and that favored by the atomic lattice. The phase shifts across successive discommensurations accumulate, allowing the modulation to remain nearly commensurate within individual domains while establishing a different average periodicity~\cite{McMillan1976,Nakanishi1977}. In two dimensions, discommensurations form lines separating locally commensurate domains. These lines may connect into networks, as observed in the nearly commensurate phase of 1T-TaS$_2$~\cite{Nakanishi1977,Spijkerman1997}. 

\noindent\textbf{Modulation patterns.}
The preceding discussion has focused on how an established modulation accommodates a periodicity mismatch through changes in its phase. When several modulation components participate, their relative amplitudes and phases introduce additional ways for charge order to organize in space. To describe these patterns, the single-component phase description can be extended to include multiple modulation directions. For a layered material, a schematic expression for the electronic density within layer $\ell$ is
\begin{equation}
    \rho_\ell(\mathbf r)=\rho_0+
    \sum_a A_{a\ell}(\mathbf r)
    \cos\!\left[\mathbf Q_a\cdot\mathbf r+
    \phi_{a\ell}(\mathbf r)\right],
    \label{eq:spatial-components}
\end{equation}
where $\mathbf r$ is the in-plane position and $a$ labels the modulation components. Each component has a reference wave vector $\mathbf Q_a$, amplitude $A_{a\ell}$, and phase $\phi_{a\ell}$~\cite{McMillan1975}. The labels $1Q$, $2Q$, and $3Q$ describe the number of principal modulation directions present within one local region. Experimentally, a tridirectional CDW and a sample containing unidirectional domains with different orientations may produce diffraction peaks along the same directions~\cite{Soumyanarayanan2013}. Distinguishing the two cases requires additional information such as the shapes and widths of these peaks~\cite{Comin2015,Choi2024}.

\noindent\textbf{Domains and domain walls.}
The phase solitons and modulation patterns introduced above provide two ways of understanding CDW domains. A domain is a region in which the charge modulation maintains a particular phase alignment relative to the atomic lattice or a particular pattern formed by its components. In the nearly commensurate phase of 1T-TaS$_2$, neighboring Star-of-David domains have different phase alignments of the same local modulation~\cite{Nakanishi1977,Spijkerman1997}. In multicomponent CDWs, neighboring domains may instead select different modulation directions or combinations of components~\cite{Gye2019,Yoshizawa2024}. Smooth elastic deformation remains possible within a domain, while phase relationships between neighboring domains determine how far spatial coherence extends across them. The term domain is also used in the collective-pinning description introduced in Section~\ref{sec:elastic}. There, an FLR domain refers to a region over which the CDW phase responds collectively to disorder, with a characteristic size set by the balance between phase stiffness and impurity pinning~\cite{Fukuyama1978,Lee1978}. Such regions are not necessarily separated by identifiable domain walls, as discussed below.

%%%%%%%%%%%%%%%% Figure 4 %%%%%%%%%%%%%%%%%%%%
\begin{figure}[H]
\centerline{\includegraphics[width=1.0\textwidth]{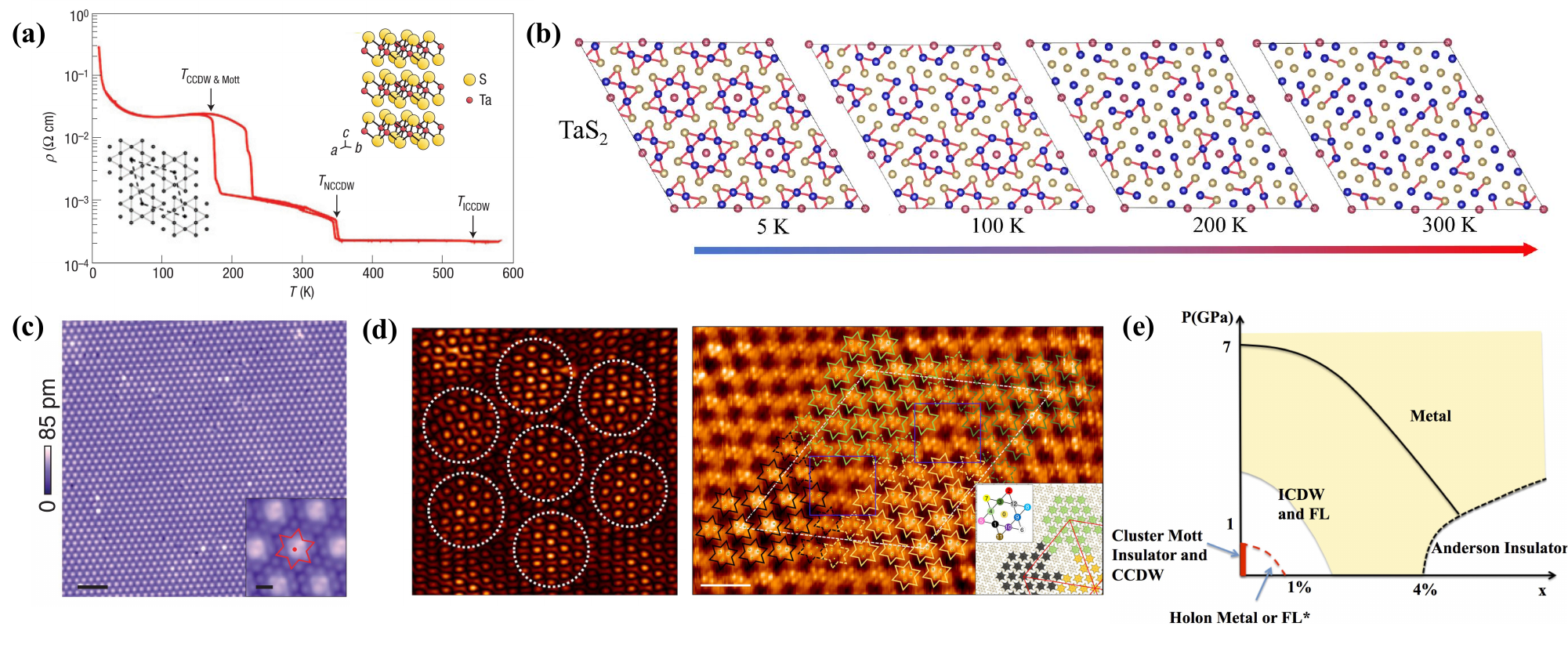}}
\caption{
In-plane organization of charge order and its electronic consequences in $1T$-TaS$_2$.
(a) Temperature dependence of the in-plane resistivity at ambient pressure, showing transitions into the ICCDW, NCCDW, and CCDW phases near 550, 350, and 190 K, respectively. The CCDW transition is accompanied by a sharp resistivity increase and thermal hysteresis. Insets show the crystal structure and Star-of-David atomic displacements~\cite{Sipos2008}.
(b) Temperature-dependent Ta atomic arrangements obtained from molecular dynamics simulations at 5, 100, 200, and 300 K, illustrating the progressive suppression of Star-of-David distortions upon heating~\cite{Tu2025}.
(c) STM image of the pristine CCDW phase at $T=6.5$ K, showing the extended triangular $\sqrt{13}\times\sqrt{13}$ Star-of-David superstructure. The inset resolves the local atomic arrangement within an individual cluster~\cite{Ma2016}.
(d) Atomic-resolution STM images of the NCCDW phase at room temperature, showing approximately hexagonal domains separated by a connected network of discommensurations. The overlaid Star-of-David patterns illustrate the relative phase shifts between neighboring domains and the reconstructed boundaries that meet at threefold junctions~\cite{Park2019}.
(e) Schematic low-temperature phase diagram as a function of pressure $P$ and dopant concentration $x$, illustrating the proposed cluster Mott and quantum spin liquid state associated with the CCDW phase, together with possible electronic states emerging upon pressure or doping, including a holon metal and a fractionalized Fermi liquid~\cite{Law2017}.
}
\label{fig:inplane-organization}
\end{figure}
%%%%%%%%%%%%%%%%%%%%%%%%%%%%%%%%%%%%%%%%%%%%%%

Domain walls connect neighboring regions with different phase alignments or modulation patterns. Across a domain wall, the CDW phase, amplitude, or relative contributions of different modulation components change over a finite distance. The discommensurations introduced above represent a particular type of domain wall separating locally commensurate regions. When multiple domain walls are present, their positions, spacing, and connectivity determine whether the domains form an ordered network or an irregular pattern. The arrangement of these boundaries also influences the phase correlations between domains. In an ordered network, phase relationships may persist across many domains, so the CDW correlation length introduced in Section~\ref{sec:elastic} is not necessarily limited by the size of an individual domain.

\subsection{In-plane organization of charge order}
\label{sec:domains}

The in-plane organization of charge order reflects the interplay between its phase rigidity and lattice commensurability. Phase rigidity resists spatial variations of the CDW phase, while coupling to the atomic lattice favors particular phase alignments associated with commensurate order. Among the many extensively studied layered CDW systems, $1T$-TaS$_2$ provides a particularly representative example of how spatial organization evolves and influences electronic properties. On cooling, anomalies in its in-plane resistivity mark transitions from the normal state to the incommensurate CDW (ICCDW), nearly commensurate CDW (NCCDW), and commensurate CDW (CCDW) phases near $550$, $350$, and $180$--$200\,\mathrm{K}$, respectively [Fig.~\ref{fig:inplane-organization}(a)]~\cite{Scruby1975,Sipos2008,Wang2020}. The NCCDW-to-CCDW transition is accompanied by a sharp resistivity increase and thermal hysteresis, with an intermediate triclinic phase appearing on warming~\cite{Ishiguro1991,Thomson1994,Ishiguro1995}.

\noindent\textbf{Incommensurate CDW.}
Below $550\,\mathrm{K}$, X-ray diffraction reveals an incommensurate CDW in $1T$-TaS$_2$ with three symmetry-related in-plane wave vectors~\cite{Scruby1975,Thomson1994}. The modulation is not locked to the atomic lattice, and STM resolves an extended periodic pattern without the network of locally commensurate domains characteristic of the NCCDW phase~\cite{Thomson1988,Thomson1994}. Additional satellite features in STM Fourier spectra suggest spatial variations beyond an ideal uniform incommensurate modulation~\cite{Thomson1994}. This ICCDW phase remains metallic despite the development of the CDW~\cite{Sipos2008,Martino2020}. ARPES reveals a dispersive Ta $5d$ band crossing the Fermi level, while inverse photoemission resolves the corresponding unoccupied electronic states~\cite{Wang2020,Sato2014}. Temperature-dependent photoemission further reveals changes in electronic spectral weight and coherence across the ICCDW-to-NCCDW transition, without the full low-energy gap characteristic of the CCDW phase~\cite{Wang2020,Yilmaz2026}.

\noindent\textbf{Nearly commensurate CDW.}
At the ICCDW-to-NCCDW transition, the local atomic structure undergoes a substantial reorganization. X-ray pair-distribution-function measurements reveal local symmetry-breaking distortions even above the ICCDW transition, while well-defined Star-of-David clusters develop upon entering the NCCDW phase~\cite{Bozin2023}. These clusters form approximately hexagonal domains separated by a connected network of discommensurations~\cite{Wu1989,Wu1990,Thomson1994}. Within the domains, the atomic-displacement pattern approaches the commensurate thirteen-Ta structure near the domain centers, as established by X-ray refinement~\cite{Spijkerman1997}. The accompanying lattice distortions have also been resolved through atomic-resolution electron microscopy and force microscopy~\cite{Hovden2016,Ono2025}. The NCCDW state therefore combines the local CDW periodicity with a larger domain-network periodicity, which produces additional satellite reflections in X-ray diffraction~\cite{Spijkerman1997,Ritschel2013}.

Within this network, neighboring domains contain laterally shifted versions of the same Star-of-David modulation. The relative phase shifts are accommodated across discommensurations, where both the CDW amplitude and the atomic-displacement pattern change~\cite{Wu1990,Spijkerman1997}. These boundaries contain reconstructed clusters and meet at threefold junctions, as identified by atomic-resolution STM and structural calculations [Fig.~\ref{fig:inplane-organization}(d)]~\cite{Park2019}. The junctions connect the boundaries into an approximately honeycomb network. Quasi-long-range positional order of these junctions has been observed on graphene-protected surfaces~\cite{Altvater2021}.

The concentrated phase changes at the boundaries coexist with continuous deformation inside the domains. Within each domain, the local CDW spacing and orientation vary between the boundary and center, including a chiral rotation pattern resolved by STM~\cite{Singh2022,Yu2023}. On cooling through the NCCDW regime, the domains grow and their internal distortions evolve, while the average CDW periodicity remains nearly unchanged~\cite{Wu1990,Yu2023}. The mismatch with the atomic lattice is therefore accommodated through both elastic deformation within domains and concentrated phase changes across discommensurations.

The resulting NCCDW state remains considerably more conducting than the CCDW phase, although its in-plane resistivity generally increases upon cooling~\cite{Sipos2008,Martino2020}. Electronic states persist near the Fermi level, with changes in spectral weight across the ICCDW-to-NCCDW transition resolved by ARPES~\cite{Wang2020,Yilmaz2026}. The reconstructed boundaries provide one possible explanation for this conducting response. Electronic-structure calculations based on STM-resolved atomic structures predict metallic states along the discommensurations and at their junctions~\cite{Park2019}. These predictions suggest conducting pathways through the domain network, although the current carried by individual boundaries has not been directly established. The presence of well-defined Star-of-David clusters in the conducting NCCDW phase raises the question of how their spatial arrangement and electronic coupling change as the system enters the insulating CCDW phase upon further cooling.

\noindent\textbf{Commensurate CDW.}
Upon cooling through the first-order NCCDW-to-CCDW transition, the dense discommensuration network gives way to extended regions of commensurate charge order. Within these regions, Star-of-David clusters form a $\sqrt{13}\times\sqrt{13}$ superstructure rotated by approximately $13.9^\circ$ relative to the atomic lattice~\cite{Scruby1975,Thomson1994}. The extended commensurate superstructure is resolved in the low-temperature STM image in Fig.~\ref{fig:inplane-organization}(c)~\cite{Ma2016}. The transition is hysteretic, and spatially resolved measurements reveal coexistence of NCCDW and CCDW regions. Crystallographic defects influence where the transformation begins and where the boundaries between these regions become pinned~\cite{Ishiguro1991,Hart2024}. The establishment of extended commensurate order is accompanied by a sharp resistivity increase, marking the onset of the low-temperature insulating state~\cite{Sipos2008,Wang2020}. Molecular dynamics simulations illustrate the thermal weakening of the local Star-of-David distortions [Fig.~\ref{fig:inplane-organization}(b)]~\cite{Tu2025}.

Although the dense NCCDW network disappears, isolated domain walls remain between regions with different translational alignments of the commensurate Star-of-David pattern~\cite{Cho2017a,Park2021}. These relative shifts are accommodated through atomic reconstruction at the boundaries, where the modified cluster structure produces electronic states within the gap of the adjoining domains. Different boundary reconstructions support different spectra, and some walls exhibit localized in-gap states without a metallic zero-bias response~\cite{Cho2017a,Park2021}. The boundaries therefore introduce local electronic structure that depends on how the commensurate regions are joined. Reorganization of the commensurate charge order produces long-lived states with lower resistance or reduced tunnelling gaps~\cite{Stojchevska2014,Tsen2015,Cho2016,Ma2016}. This weakening of the insulating response is accompanied by changes in low-energy electronic spectral weight~\cite{Zwick1998,Huber2025}. One observed form of the reorganized charge order is a mosaic of phase-shifted domains that retain recognizable Star-of-David clusters. Within these mosaics, low-energy spectral weight extends into the domains as well as their boundaries~\cite{Cho2016,Ma2016}. The recovery of low-energy electronic states within regions that preserve the cluster structure raises the question of what determines whether electrons remain mobile or become localized on these clusters.

\noindent\textbf{Mott localization and spin correlations.}
The insulating response of the CCDW phase has long been interpreted in terms of electron localization on the Star-of-David clusters~\cite{Fazekas1979}. In an isolated-layer description, the reconstructed orbitals of the thirteen Ta sites within each cluster produce a narrow, nominally half-filled band containing one electron per cluster. Coulomb repulsion suppresses charge transfer between clusters when it is sufficiently strong compared with the intercluster bandwidth, producing a cluster Mott state~\cite{Fazekas1979,Law2017}. The charge order superstructure thus defines the electronic units on which localization occurs. A gap and cluster-associated occupied and unoccupied features in tunnelling spectra support this picture, with the features interpreted as Hubbard states~\cite{Kim1994,Cho2015,Cho2016}. A narrow occupied band and temperature-dependent spectral-weight redistribution observed by ARPES have likewise been associated with correlation-driven localization~\cite{Perfetti2005,Perfetti2006,Perfetti2008}, while a weakly dispersing unoccupied feature resolved by inverse photoemission has been assigned to an upper Hubbard band~\cite{Sato2014}. Within this localized-electron description, each cluster retains an effective spin-$1/2$ degree of freedom.

These cluster spins occupy a triangular lattice, where antiferromagnetic interactions are geometrically frustrated. Their arrangement motivates a quantum spin liquid as a possible low-temperature state within the commensurate charge superstructure [Fig.~\ref{fig:inplane-organization}(e)]~\cite{Law2017}. Persistent spin dynamics and the absence of conventional long-range magnetic order support this possibility~\cite{Klanjsek2017,Kratochvilova2017,ManasValero2021}, while low-temperature specific-heat contributions have motivated descriptions involving gapless spin excitations~\cite{Murayama2020,ManasValero2021}. The ability of these excitations to carry heat remains unsettled. Thermal-conductivity measurements report both an undetectably small residual linear term~\cite{Yu2017a} and a finite contribution suppressed by quenched disorder, interpreted as heat transport by mobile, electrically neutral excitations~\cite{Murayama2020}. A possible spectroscopic signature of electron fractionalization has also been reported in single-layer $1T$-TaS$_2$, where a gapped, weakly dispersing feature is accompanied by a momentum-dependent continuum. These features and their contrasting responses to surface doping with magnetic and nonmagnetic atoms have been interpreted as possible evidence for electron fractionalization in a Mott state~\cite{Chen2025}. The observations motivate spin-liquid descriptions, although the nature and generality of the proposed low-energy excitations remain unresolved.

The applicability of this cluster Mott and spin-liquid picture to bulk $1T$-TaS$_2$ also depends on the coupling between layers. Bulk band dispersion, termination-dependent spectra, and anisotropic infrared charge dynamics indicate that interlayer organization plays an important role in determining the insulating electronic state~\cite{Wang2020,Butler2020,Lee2021,Tiwari2026}. This interlayer coupling also affects whether cluster spins remain active at low energy. Section~\ref{sec:stacking} examines the interlayer organization of charge order and its consequences for these electronic and spin degrees of freedom.

\subsection{Interlayer organization of charge order}
\label{sec:stacking}

The in-plane structures discussed in Section~\ref{sec:domains} leave open how charge order is arranged between neighboring layers. Interlayer coupling influences the relative alignment of the modulations and favors particular CDW stacking sequences. We use several TaS$_2$-related compounds as representative examples to examine how CDW layers stack and how they interact with electronically inequivalent neighboring layers.

%%%%%%%%%%%%%%%% Figure 5 %%%%%%%%%%%%%%%%%%%%
\begin{figure}[!ht]
\centerline{\includegraphics[width=1.0\textwidth]{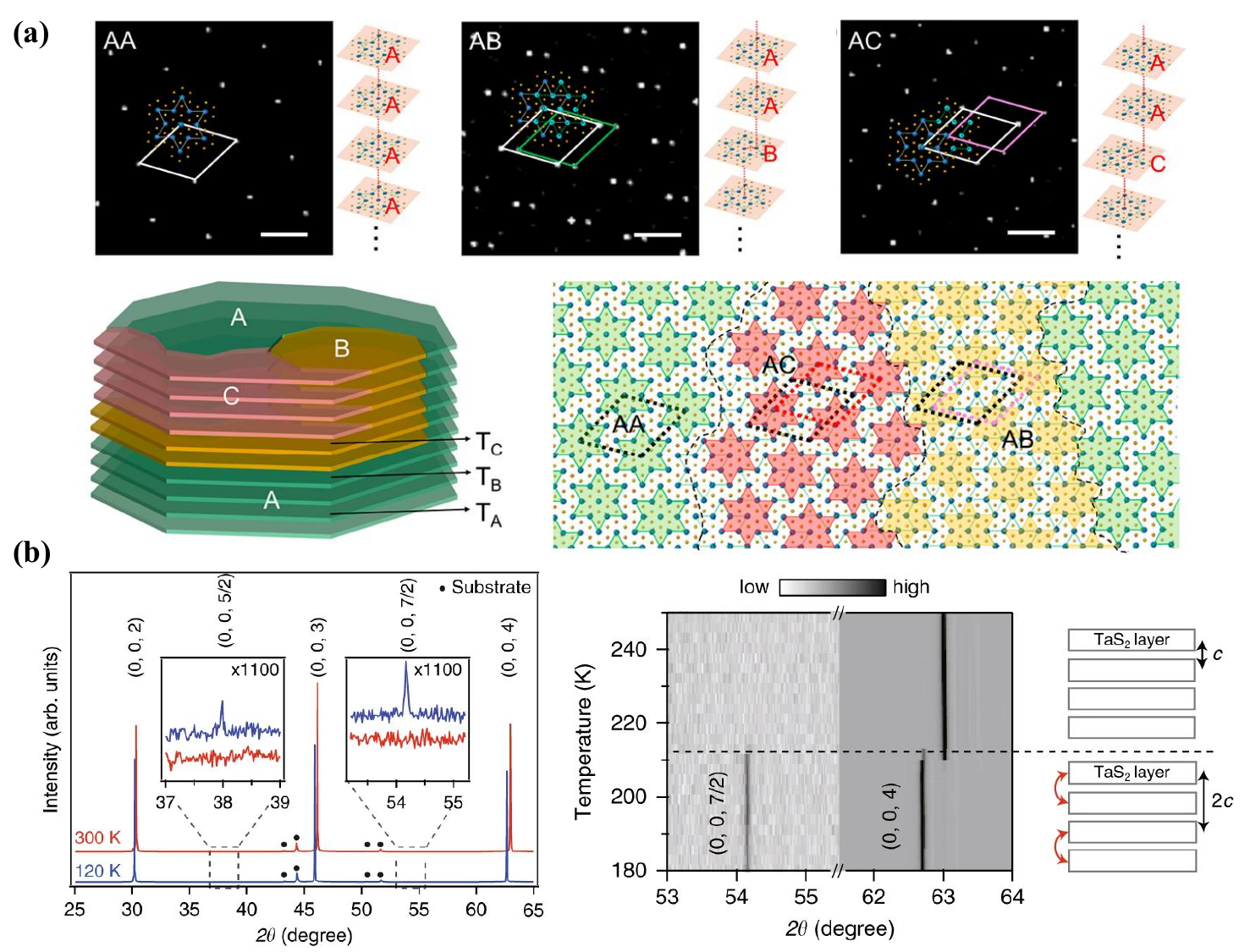}}
\caption{
Interlayer organization of charge order in $1T$-TaS$_2$.
(a) Cryogenic transmission electron microscopy images of the CCDW phase at $T=77$ K, showing three distinct stacking arrangements of the Star-of-David (SoD) superstructure. In AA stacking, the SoD centers in neighboring layers are vertically aligned, while AB and AC stacking involve lateral displacements toward inner-ring and outer-ring Ta sites, respectively. The lower schematics illustrate the coexistence of different CDW stacking domains in three dimensions and their spatial distribution within the sample~\cite{Wang2023}.
(b) X-ray diffraction measurements along the $c$ axis at 120 and 300 K. The half-integer reflections $(0,0,5/2)$ and $(0,0,7/2)$ observed at low temperature indicate a doubling of the out-of-plane periodicity. The temperature evolution of the $(0,0,7/2)$ and $(0,0,4)$ reflections shows the disappearance of this additional periodicity near 212 K upon warming. The schematic illustrates the corresponding interlayer dimerization, with a doubled period of $2c$, suggesting the formation of a band-insulating state through interlayer hybridization at low temperatures~\cite{Wang2020}.
}
\label{fig:interlayer-stacking}
\end{figure}
%%%%%%%%%%%%%%%%%%%%%%%%%%%%%%%%%%%%%%%%%%%%%%

\noindent\textbf{Stacking of Star-of-David charge order.}
The commensurate CDW in $1T$-TaS$_2$ supports several stacking arrangements, distinguished by the relative lateral positions of the Star-of-David patterns in neighboring layers. Each Star-of-David in the commensurate phase of $1T$-TaS$_2$ contains a central Ta atom, six inner-ring Ta atoms, and six outer-ring Ta atoms. In the local-pair notation, these positions are grouped as A, B, and C/C$'$, respectively~\cite{Wu2022}. A more detailed convention distinguishes C and L outer-ring positions based on their different interlayer alignments when the sulfur sublattice is included~\cite{Lee2023}. In the local-pair notation, AA stacking places the central A atom of the upper SoD directly above the central A atom of the lower SoD. In AB and AC stacking, the upper SoD center lies above an inner-ring B site or an outer-ring C site of the lower SoD, respectively [Fig.~\ref{fig:interlayer-stacking}(a)]~\cite{Wu2022}. The succession of these interlayer alignments defines the CDW stacking sequence. In AL stacking, the SoD centers are vertically aligned within each pair of layers, while successive pairs are laterally displaced by the L shift~\cite{Lee2019,Lee2023}. The local stacking determined by low-energy electron diffraction near a cleaved surface is consistent with AL stacking~\cite{Witte2019}.

The stacking arrangements introduced above are closely tied to the in-plane CDW, as illustrated by their reorganization across the NCCDW-to-CCDW transition. A three-layer out-of-plane periodicity of the NCCDW modulation has been observed in bulk crystals and thin flakes, reflected in relatively sharp CDW satellites near $l=\pm1/3$~\cite{Ritschel2015,LeGuyader2017,Stahl2020}. Upon entering the CCDW phase, the CDW retains sharp in-plane superlattice reflections~\cite{Stahl2020}, while its out-of-plane scattering is broader than that in the NCCDW phase~\cite{Ritschel2015,LeGuyader2017,Stahl2020}. The broad intensity profiles have been interpreted in terms of vertically aligned SoD pairs separated by irregular lateral shifts between successive pairs~\cite{Nakanishi1984,Ritschel2015,Stahl2020}, with the local pairing supported by near-surface structural measurements and the doubled out-of-plane periodicity observed in bulk samples [Fig.~\ref{fig:interlayer-stacking}(b)]~\cite{Witte2019,Wang2020}. Different CDW stacking arrangements also form interconnected domains in thin CCDW samples [Fig.~\ref{fig:interlayer-stacking}(a)]~\cite{Wang2023}. The fraction of paired CDW layers increases on cooling within the CCDW phase, as inferred from statistical modeling of temperature-dependent diffraction profiles measured on an exfoliated flake~\cite{Burri2025}. The stacking arrangements described above influence the overlap of the low-energy electronic states hosted by neighboring SoDs and hence their interlayer hopping~\cite{Ritschel2015}. Next we examine how this stacking-dependent hybridization contributes to the insulating gap alongside electron correlations.

\noindent\textbf{Band insulator vs. Mott insulator.}
The insulating behavior of the CCDW phase of $1T$-TaS$_2$ has been discussed in terms of two mechanisms: (1) Mott localization and (2) band-gap formation through interlayer hybridization. As discussed in Section~\ref{sec:domains}, the narrow, nominally half-filled electronic state associated with an isolated SoD layer is susceptible to Mott localization driven by Coulomb interactions. In the bulk CCDW phase, the paired SoD arrangements provide another route to insulation. Each pair contains two electrons in two narrow SoD-derived states. Interlayer hybridization splits these states into bonding and antibonding bands, opening an insulating gap when the splitting exceeds the residual band dispersion~\cite{Ritschel2018,Lee2019}.  This interlayer-dimerization picture is supported by several complementary studies of the low-energy electronic structure. As mentioned earlier, the half-integer X-ray reflections in Fig.~\ref{fig:interlayer-stacking}(b) reveal a doubled structural periodicity along the $c$ axis, supporting the interlayer-dimerization picture~\cite{Wang2020}. The anisotropic evolution of the optical gap, together with electronic-structure calculations, supports a Peierls-like interlayer-dimerization mechanism for bulk gap formation~\cite{Tiwari2026}. The insulating state is also found to be sensitive to interlayer coupling, as uniaxial strain substantially reduces the gap and brings a narrow correlated band close to the Fermi level~\cite{Nicholson2024}. 

The balance between interlayer hybridization and Coulomb interactions changes when SoD layers are weakly paired or unpaired~\cite{Bae2025}. Their narrow electronic states may support Mott localization or correlated metallic behavior, depending on the coupling to surrounding layers. In partially disordered CDW stacks, for example, isolated unpaired layers may be Mott insulating, whereas consecutive unpaired layers may develop sufficient interlayer hopping to form correlated metals~\cite{Hua2026}. The distinction between paired and unpaired layers is also relevant at crystal surfaces, where the surface termination may preserve or interrupt interlayer pairing. A larger hybridization gap is associated with paired layers, while a smaller correlation-driven gap may persist where pairing is interrupted~\cite{Butler2020,Petocchi2022}. However, the correspondence between the insulating gap and the apparent surface stacking alignment is not unique, as similar insulating spectra have been observed for different alignments~\cite{Wu2022}. These observations may be reconciled by subsurface CDW reconstruction, which may restore pairing near the surface while leaving unpaired layers deeper in the crystal~\cite{Lee2023,Yang2024}. The two insulating mechanisms also remain coupled through interlayer hopping~\cite{Lin2025}. Thus, the distinction between band and Mott insulation is not necessarily a choice between two mechanisms for the entire crystal. Interlayer pairing may dominate bulk gap formation, while locally Mott-insulating or correlated metallic states survive depending on the three-dimensional organization of CDW stacking. Whether neighboring SoDs form interlayer pairs is an important question because it affects the low-energy spin degrees of freedom. It determines whether local moments survive on unpaired SoDs or are quenched through interlayer singlet formation~\cite{Lee2019,Lee2021}.

\begin{figure}[!ht]
\centerline{\includegraphics[width=1.0\textwidth]{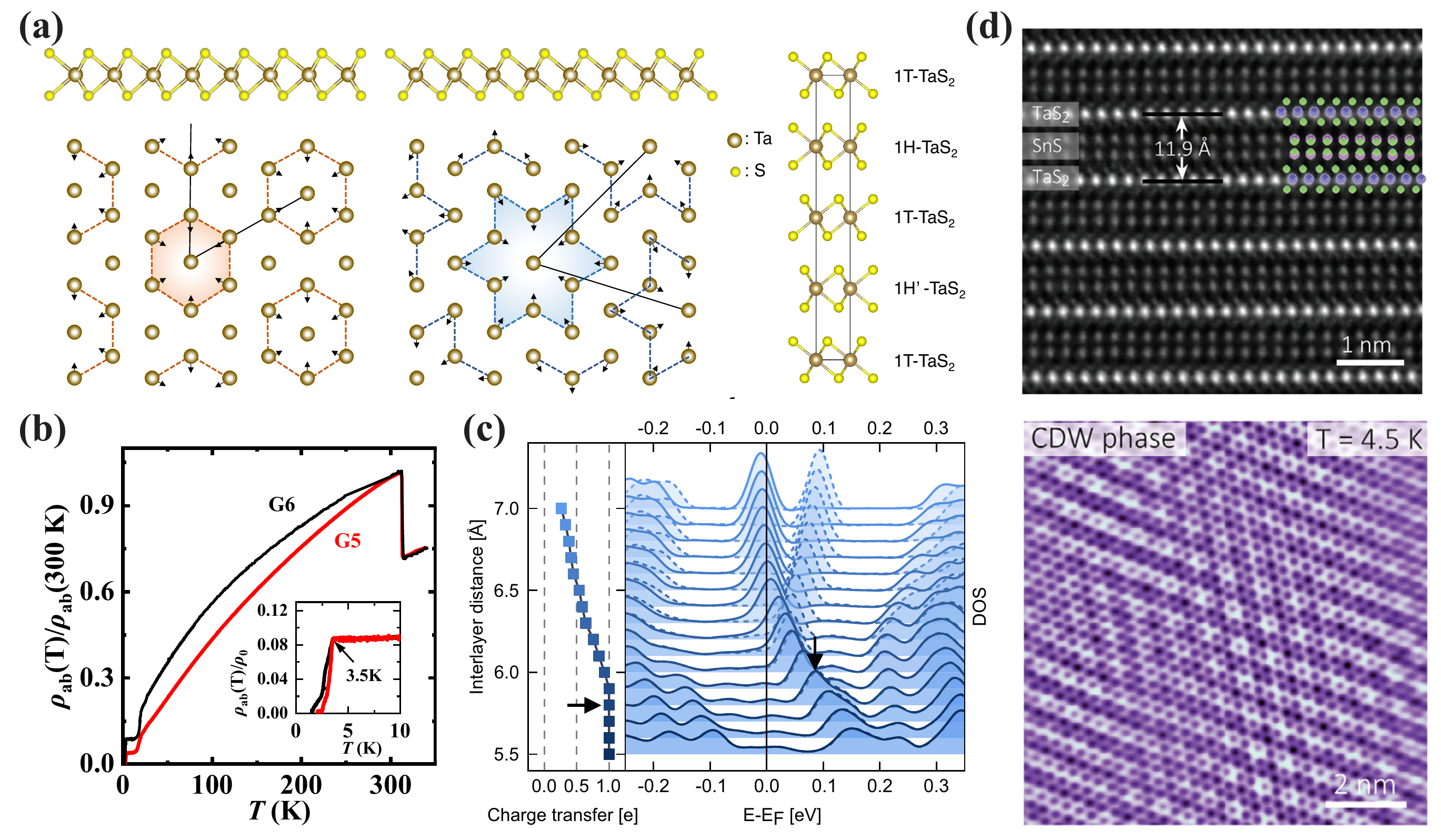}}
\caption{
Charge order in electronically inequivalent and lattice-mismatched layers of TaS$_2$-based compounds.
(a) Schematic structures of $1H$-TaS$_2$ with a $3\times3$ CDW and $1T$-TaS$_2$ with a $\sqrt{13}\times\sqrt{13}$ Star-of-David modulation, together with the alternating T and H layers in $4H_b$-TaS$_2$. The $3\times3$ pattern shown here refers to monolayer $1H$-TaS$_2$, whereas the H layers in bulk $4H_b$-TaS$_2$ exhibit a $2\times2$ CDW~\cite{Yang2025}.
(b) Temperature dependence of the normalized in-plane resistivity of $4H_b$-TaS$_2$ samples, showing a sharp CDW transition near 315 K associated with the T layers and a weaker feature near 22 K associated with the H layers. The inset shows the superconducting transition near 3.5 K~\cite{Liu2025}.
(c) Calculated charge transfer from the T to H layer and the corresponding T-layer density of states as functions of interlayer separation in a $1T$/$1H$-TaS$_2$ bilayer. Increasing the interlayer distance reduces charge transfer and restores partial occupation of the narrow Star-of-David-derived band, illustrating the sensitivity of its electronic filling to the neighboring layer~\cite{Crippa2024}.
(d) Cross-sectional scanning transmission electron microscopy image of the misfit compound $(\mathrm{SnS})_{1.15}\mathrm{TaS}_2$, showing alternating SnS and $1H$-TaS$_2$ layers with a TaS$_2$ layer separation of approximately 11.9~\AA. The lower image shows filtered STM topography of the TaS$_2$ surface at $T=4.5$ K, interpreted as evidence for a $3\times3$ CDW modulation~\cite{Li2024a}.
}
\label{fig:inequivalent-layers}
\end{figure}

\noindent\textbf{Charge order in inequivalent layers.}
The interlayer organization of charge order becomes more complex in $4H_b$-TaS$_2$, where electronically inequivalent layers alternate within the same crystal~\cite{DiSalvo1973,Ribak2020}. This polytype consists of octahedrally coordinated T layers and trigonal-prismatically coordinated H layers [Fig.~\ref{fig:inequivalent-layers}(a)]~\cite{Liu2025}. The T layers retain the $\sqrt{13}\times\sqrt{13}$ SoD modulation, whereas the H layers exhibit a bulk $2\times2$ CDW, distinct from the approximately $3\times3$ modulation of $2H$-TaS$_2$~\cite{Yang2025}. Their distinct temperature scales are reflected in the in-plane resistivity, with a sharp anomaly near 315 K associated with the T-layer CDW and a weaker feature near 22 K associated with the H-layer CDW [Fig.~\ref{fig:inequivalent-layers}(b)]~\cite{Liu2025}.  The two modulations also differ in their correlations along the stacking direction. The H-layer CDW preserves in-phase correlations between H and H$'$ layers within the crystallographic unit cell, with much weaker correlations between unit cells~\cite{Yang2025}. Its periodicity also depends on the local layer environment, with $3\times3$ and $2\times2$ modulations reported at surface and subsurface H layers, respectively~\cite{Li2026}. The T-layer CDW, in contrast, shows little coherence between successive T layers~\cite{Yang2025}. This weak interlayer coupling is accompanied by the coexistence of two mirror-related SoD orientations in $4H_b$-TaS$_2$~\cite{Gofman2026,Date2026}. The bulk $1T$-TaS$_2$ samples examined in comparison show a more uniform CDW orientation over much larger areas~\cite{Gofman2026}. Calculations attribute this contrast to weaker interlayer interactions between the T-layer CDW patterns in the $4H_b$ structure~\cite{Gofman2026}. 

The intervening H layers in $4H_b$-TaS$_2$ both weaken the coupling between T-layer CDW patterns and modify the filling of their SoD-derived states through charge transfer. This charge transfer from T to H layers depletes the narrow SoD-derived state, moving it away from the nominal half-filling favorable to Mott localization~\cite{Bang2024,Almoalem2024,Date2026}. Calculations for a $1T$/$1H$-TaS$_2$ bilayer illustrate this sensitivity to the layer environment. Increasing the interlayer separation reduces charge transfer and restores partial occupation of the narrow T-layer band [Fig.~\ref{fig:inequivalent-layers}(c)]~\cite{Crippa2024}. The associated charge transfer is suggested to strengthen upon further cooling as the interlayer separation decreases~\cite{MathewRoy2025}. The filling also depends on the local layer environment. T layers beneath H-terminated surfaces exhibit a gapped electronic state consistent with nearly complete depletion of the narrow band, whereas exposed T layers retain partial filling~\cite{Date2026}. In lightly Se-substituted samples, locally increased filling is accompanied by the development of Mott-Hubbard spectral features~\cite{Wu2026}. The possible survival of correlated cluster states is therefore closely connected to interlayer charge transfer and the local electronic environment of the T layers.

The interlayer environment also imposes structural constraints on charge order, particularly when neighboring layers have mismatched lattice periodicities.  Such lattice mismatch is characteristic of misfit layered compounds, in which rocksalt-like sheets alternate with transition-metal dichalcogenide layers such as TaS$_2$ and NbSe$_2$. However, CDWs have rarely been identified in misfit compounds, and their reported signatures are generally weak~\cite{Li2024a,Wang2025a}. In $(\mathrm{SnS})_{1.15}\mathrm{TaS}_2$, the alternating SnS and $1H$-TaS$_2$ layers are resolved in the upper image of Fig.~\ref{fig:inequivalent-layers}(d). The lower image shows filtered STM topography at $T=4.5$ K, interpreted as evidence for a $3\times3$ CDW modulation~\cite{Li2024a}. A Hall anomaly near 50 K is also consistent with weak CDW formation~\cite{Wang2025a}. More recent studies of SnS- and PbS-based TaS$_2$ misfits reveal incommensurate CDW modulations with short-range, anisotropic spatial correlations~\cite{Sajan2026}. The lattice mismatch produces a uniaxial moir\'e potential that breaks the equivalence of CDW ordering directions, while interlayer charge transfer may further modify the preferred wave vectors~\cite{Sajan2026}. In the SnS-based compound, possible Sn/Ta cross-substitution may also influence the electronic filling, providing another contribution distinct from direct interlayer charge transfer~\cite{Wang2025a}.

%%%%%%%%%%%%%%%% Figure 6 %%%%%%%%%%%%%%%%%%%%
%%%%%%%%%%%%%%%%%%%%%%%%%%%%%%%%%%%%%%%%%%%%%%

\subsection{Intertwined and competing orders}
\label{sec:intertwined}

Coupling to spin order and superconductivity introduces additional constraints on the spatial organization of charge order. In intertwined states, the relative positions and phases of different order parameters become part of the ordered structure, so that rearranging one modulation may also affect the others. The development of superconductivity may also suppress the charge order amplitude or modify its spatial correlations, reflecting competition between the two orders. These effects may coexist, as illustrated by stripe-ordered cuprates, where the organization of charge and spin stripes also influences superconducting coherence.

\begin{figure}[!ht]
\centerline{\includegraphics[width=1.0\textwidth]{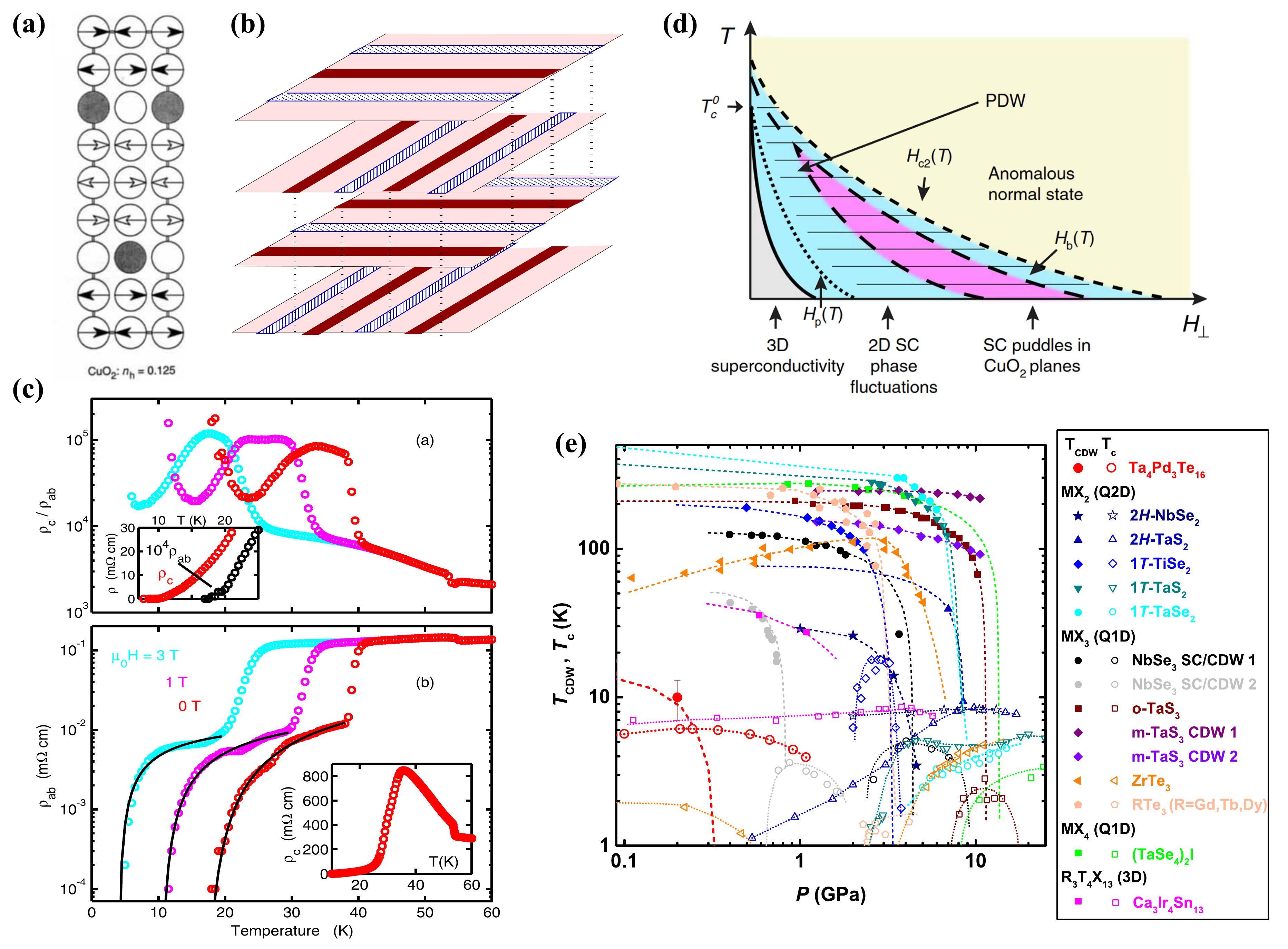}}
\caption{
Intertwined and competing orders in striped cuprates and other charge order systems.
(a) Schematic spin and charge stripe pattern in a CuO$_2$ plane at hole doping $x=1/8$ in a striped cuprate. The hole-rich stripes act as antiphase boundaries of the antiferromagnetic spin order~\cite{Tranquada1995}.
(b) Schematic stacking of stripe-ordered CuO$_2$ planes, showing the $90^\circ$ rotation of the stripe orientation between neighboring layers. For a proposed antiphase PDW, the spatial sign reversals of the superconducting order parameter frustrate the interlayer Josephson coupling~\cite{Berg2007}.
(c) Temperature dependence of the resistivity anisotropy $\rho_c/\rho_{ab}$ (upper) and in-plane resistivity $\rho_{ab}$ (lower) in stripe-ordered La$_{1.875}$Ba$_{0.125}$CuO$_4$ under magnetic fields parallel to the $c$ axis. The large anisotropy and separation between in-plane and out-of-plane superconducting coherence indicate effective decoupling of the CuO$_2$ planes. Solid lines in the lower panel are fits to a two-dimensional superconducting fluctuation form~\cite{Li2007}.
(d) Schematic phase diagram as a function of temperature $T$ and perpendicular magnetic field $H_\perp$ for stripe-ordered La-214 cuprates, based on high-field transport measurements. The hatched region indicates a regime consistent with PDW correlations, where an additional in-plane magnetic field enhances interlayer superconducting coherence~\cite{Shi2020a}. 
(e) Pressure dependence of the CDW transition temperature $T_{\mathrm{CDW}}$ (filled symbols) and superconducting transition temperature $T_c$ (open symbols) in representative quasi-one-dimensional, quasi-two-dimensional, and three-dimensional CDW materials~\cite{Shi2020b}.
}
\label{fig:intertwined-competing}
\end{figure}

\noindent\textbf{Intertwined orders.}
Charge order becomes intertwined with spin order or superconductivity when their spatial patterns are coupled~\cite{Fradkin2015}. In stripe-ordered La-214 cuprates, charge stripes act as antiphase boundaries of the antiferromagnetic order, resulting in a spin modulation with twice the charge modulation period [Fig.~\ref{fig:intertwined-competing}(a)]~\cite{Tranquada1995}. A pair density wave has been proposed to connect this stripe organization to superconductivity~\cite{Berg2007}. Unlike uniform superconductivity, a PDW involves Cooper pairs with finite center-of-mass momentum, giving rise to a spatially modulated superconducting order parameter~\cite{Agterberg2020}.  For a unidirectional PDW with equal-amplitude components at opposite wave vectors $+\mathbf{Q}$ and $-\mathbf{Q}$, the superconducting order parameter undergoes periodic $\pi$ phase reversals and is coupled to the charge-stripe pattern through their relative periodicities and phases~\cite{Berg2009,Agterberg2020}.

Within the CuO$_2$ planes, charge stripes form domains in which their orientation and spatial correlations are influenced by competing electronic interactions, lattice anisotropy, and quenched disorder~\cite{Kivelson2003,Dagotto2005}. The sensitivity of stripe organization to lattice constraints is illustrated by the reorientation of stripes under uniaxial pressure in La-214 cuprates~\cite{Wang2022a}. Charge order may also exhibit pronounced spatial inhomogeneity. In HgBa$_2$CuO$_{4+y}$, short-range CDW domains are spatially anticorrelated with oxygen-interstitial-rich regions~\cite{Campi2015}. Such heterogeneity may create different local environments for superconducting pairing. In La-214 cuprates, PDW correlations have been proposed to develop preferentially in stripe-ordered regions, while more uniform regions may support conventional $d$-wave superconductivity~\cite{Chen2025a}. These two pairing states may compete for the ground state at low temperatures and high magnetic fields.  The low-temperature, high-field phase diagram of stripe-ordered La-214 cuprates has been established~\cite{Shi2020,Shi2021}. Within this phase diagram, experimental evidence suggests that PDW correlations are favored as uniform superconductivity is suppressed [Fig.~\ref{fig:intertwined-competing}(d)]~\cite{Shi2020a}.

When PDW correlations develop within individual CuO$_2$ planes, the relative orientation of charge stripes in adjacent planes becomes important for establishing interlayer superconducting coherence. In the low-temperature tetragonal structure of stripe-ordered La-214 cuprates, the stripe directions rotate by $90^\circ$ between neighboring planes. For a sign-changing PDW, this arrangement frustrates the leading interlayer Josephson coupling [Fig.~\ref{fig:intertwined-competing}(b)]~\cite{Berg2007}. Such frustration provides a possible explanation for the pronounced separation between in-plane and three-dimensional superconducting coherence in La$_{1.875}$Ba$_{0.125}$CuO$_4$ [Fig.~\ref{fig:intertwined-competing}(c)]~\cite{Li2007}. In Eu- and Nd-doped La$_{2-x}$Sr$_x$CuO$_4$, an additional magnetic field parallel to the planes partially enhances the interlayer superconducting response, consistent with a reduction of Josephson frustration~\cite{Shi2020a}. Nevertheless, the angular dependence of the interlayer critical current in La$_{1.875}$Ba$_{0.125}$CuO$_4$ deviates from the prediction for an ideal stacked PDW~\cite{Lozano2022}, indicating that the actual pairing arrangement may be more complex.

The coupling of charge order and superconductivity also changes the possible topological defects of a PDW state. In a two-component PDW, certain dislocations of the associated charge modulation may bind half vortices of the superconducting phase, forming composite defects~\cite{Agterberg2008,Berg2009}. Such defects connect the plastic rearrangement of charge order discussed in Section~\ref{sec:plastic} to changes in superconducting phase coherence. In Bi$_2$Sr$_2$CaCu$_2$O$_{8+\delta}$, dislocations of charge-related electronic modulations have been observed near regions where the inferred PDW phase changes by $\pi$~\cite{Du2020}. This spatial correspondence is consistent with the proposed composite defects, although their coupled phase winding remains to be established directly.

\noindent\textbf{Competing orders.}
Superconductivity may influence both the amplitude and spatial organization of charge order. In underdoped YBa$_2$Cu$_3$O$_{6+x}$, the CDW scattering intensity decreases below the superconducting transition and recovers when superconductivity is suppressed by a magnetic field~\cite{Ghiringhelli2012,Chang2012}. At higher fields, a three-dimensionally correlated CDW develops with substantially stronger interlayer correlations, while its in-plane ordering wave vector remains nearly unchanged~\cite{Gerber2015}. The competition thus involves a reorganization of interlayer CDW correlations in addition to changes in the scattering intensity.

External pressure also tunes the relative stability of charge order and superconductivity. In Ta$_4$Pd$_3$Te$_{16}$, a weak incommensurate checkerboard CDW coexists with superconductivity and shows a slight reduction in scattering intensity below $T_c$~\cite{Shi2020b}. The pressure dependences of $T_{\mathrm{CDW}}$ and $T_c$ in this and other materials are compared in Fig.~\ref{fig:intertwined-competing}(e)~\cite{Shi2020b}.

%%%%%%%%%%%%%%%% Figure 7 %%%%%%%%%%%%%%%%%%%%
%%%%%%%%%%%%%%%%%%%%%%%%%%%%%%%%%%%%%%%%%%%%%%

Beyond changes in transition temperatures, competition between charge order and superconductivity may also be reflected in spatial correlations of the CDW. Long-range CDW order may be suppressed while short-range charge correlations survive, as observed in $2H$-NbSe$_2$ under controlled disorder~\cite{Cho2018}. Similar behavior is also observed in cuprates, where different charge order components respond differently to the development of superconductivity~\cite{Wen2019}. Even the modulation amplitude and spatial coherence may evolve differently. Superconductivity has been suggested to suppress the amplitude-sensitive response while enhancing phase coherence, based on an analysis of CDW diffraction profiles~\cite{Lee2026}.

\section{Conclusions and outlook}
\label{sec:outlook}

The studies reviewed here highlight three connected aspects of charge order physics: elasticity, plasticity, and spatial organization. Elastic rigidity determines the energy cost of deforming the charge modulation, while phase slips and dislocations provide pathways for strain relaxation and irreversible rearrangement. The spatial organization of charge order, including domain patterns and interlayer stacking, reflects the constraints imposed by lattice commensurability, disorder, and other electronic orders. Together, these aspects provide a unified perspective on the organization and collective response of charge order, connecting the classical physics of CDW pinning and sliding in conventional quasi-one-dimensional conductors to the various charge orders found in modern quantum materials.

Several important questions remain open. In sliding CDW systems, the dynamical behavior at driving forces well beyond the depinning threshold remains poorly understood. Establishing the nonequilibrium phase diagram at high drives may reveal transitions between elastic sliding, plastic flow, and dynamically reordered states. For higher-dimensional CDWs, where strong pinning is often prominent, a central question is under what conditions collective motion emerges and how it differs from the sliding dynamics of quasi-one-dimensional conductors. Another unresolved issue is why charge order remains robust in materials such as $1T$-TaS$_2$, while it is substantially weakened in some misfit TaS$_2$ compounds. Resolving this contrast requires understanding how interlayer coupling, charge transfer, and structural mismatch affect the stability and spatial organization of charge order. Finally, the possible existence of PDW states beyond stripe-ordered cuprates raises questions about their spatial organization and their relationship with charge order in these materials, particularly whether their modulations and phase structures are intrinsically coupled.

\section{Acknowledgments}
This work was supported by the National Natural Science Foundation of China (No. 12174277), Beijing National Laboratory for Condensed Matter Physics (No. 2024BNLCMPKF011) and the Open Research Fund of State Key Laboratory of Quantum Functional Materials (No. QFM2025KF007). Z.S. also acknowledges support from the Jiangsu Specially Appointed Professors Program.

\end{document}